%% file: __ms__.tex
\documentclass[twocolumn]{aastex701}

\usepackage{lineno}

\usepackage{amsmath}
\usepackage{cancel}
\usepackage{empheq}
\usepackage[T1]{fontenc}
\usepackage{multirow}

\input{__new_commands__}

\newcommand{\be}{\begin{eqnarray}}
\newcommand{\ee}{\end{eqnarray}}
\def\ba#1\ea{\begin{align}#1\end{align}}

\newcommand{\black}{\color{black}}
\definecolor{jgreen}{rgb}{0.4,0.6,0.1}

\shorttitle{Bending, Bouncing, and Breaking of Warped Accretion Disks}
\shortauthors{Li and Lithwick}

\graphicspath{{./}{figures/}}

\begin{document}

\title{Bending, Bouncing, and Breaking of Warped Accretion Disks}


\author[0000-0001-5550-7421]{Jiaru Li}
\affiliation{Center for Interdisciplinary Exploration and Research in Astrophysics (CIERA), Northwestern University, 1800 Sherman Ave, Evanston, IL 60201, USA}
\affiliation{Department of Applied Mathematics and Theoretical Physics, University of Cambridge, Centre for Mathematical Sciences, Wilberforce Road, Cambridge CB3 0WA, UK}
\email{jl2703@cam.ac.uk}

\author[0000-0003-4450-0528]{Yoram Lithwick}
\affiliation{Center for Interdisciplinary Exploration and Research in Astrophysics (CIERA), Northwestern University, 1800 Sherman Ave, Evanston, IL 60201, USA}
\affiliation{Department of Physics and Astronomy, Northwestern University, 2145 Sheridan Rd, Evanston, IL 60208, USA}
\email{ylithwick@gmail.com}

\begin{abstract}
We solve for the inclination profile of a steadily warped accretion disk, and find the threshold warp for the disk to break.
We consider pressure-supported Keplerian viscous disks, which are relevant for protoplanetary disks and for disks around black holes.
A warped disk quickly flattens itself out in the absence of perturbers.
Hence observed warps are likely {\it steady} and {\it forced}.
We study such warps by fixing the disk's inner and outer inclinations, and allowing the region in between to reach steady state. 
We find that when the warp is sufficiently small ($\psi\lesssim  \psi_{\rm crit} = 2\sqrt{\alpha}$, where $\psi$ is the warp and $\alpha$ is the Shakura-Sunyaev parameter), the inclination profile remains smooth;
but for $\psi\gtrsim \psi_{\rm crit}$, the disk breaks into misaligned flat plates.
\citet{Dogan.2018.MNRAS} found a similar breaking criterion in the diffusive regime. 
We show that it applies in the wave-like regime as well.
We find that the disk breaks when the warp induces extreme bouncing of the scale height, which limits the specific torque that the disk can support.
We derive these results with a simple nonlinear theory that is largely based on~\citet{Ogilvie.2013.MNRAS}, and verify the theory with  Athena++ hydrodynamical simulations.
\end{abstract}



\section{Introduction}
\label{sec:intro}

Accretion disks are not always flat. 
Gas orbiting a central object at different radii may have different inclinations, producing a warped disk.
Recent observations suggest that warps are common in both protoplanetary disks and accretion disks around black holes.
At the same time, the theory of warped disks has developed substantially, and a large number of numerical studies have explored their dynamics.

\subsection{Observations}

Many protoplanetary disks exhibit narrow, azimuthally confined dark lanes in near-infrared scattered-light images~\citep[e.g.,][]{Marino.2015.ApJ, Stolker.2017.ApJ, Benisty.2018.A&A, Casassus.2018.MNRAS, Muro-Arena.2020.A&A, Keppler.2020.A&A, Kraus.2020.Sci, Debes.2023.ApJ}.
These ``azimuthal shadows'' are commonly interpreted as being cast by a misaligned inner disk, implying that the disk is either strongly warped or broken \citep[see][for a review]{Benisty.2023.ASPC}.
More directly, images of the triple-star system GW Ori show an inner ring that is misaligned with the outer disk, providing clear evidence for a broken disk \citep{Kraus.2020.Sci}.
In TW Hya, \citet{Lin.2026.arXiv} find geometric evidence for a warp from JWST/NIRCam imaging.

More evidence for warped geometries comes from~\citet{Bohn.2022.A&A}, who compared inner-disk orientations measured with VLTI/GRAVITY with outer-disk orientations measured with ALMA, finding unambiguous misalignments in six systems.
Likewise, HST and JWST scattered-light images reveal asymmetric lobes above and below the midplane in many edge-on disks (15 of 20), suggesting that a large fraction of protoplanetary disks host tilted inner regions~\citep{Watson.2007.AJ, Villenave.2024.ApJ}.

Complementary evidence comes from molecular-line observations, which reveal $m=1$ velocity structures in many disks, a kinematic signature consistent with warped gas flows \citep[e.g.,][]{Panic.2010.A&A, Pineda.2014.ApJ, Casassus.2015.ApJ, Winter.2025.ApJ}.
There is also evidence from the time domain: ``dipper stars'' exhibit quasi-periodic or aperiodic dimming events in their optical and infrared light curves, which have been attributed to occultations by a warped inner disk~\citep{Cody.2014.AJ, Stauffer.2015.AJ, Ansdell.2016.ApJ, Ansdell.2020.MNRAS}. 
 
Observational evidence for warps has also been found in disks around black holes.
In active galactic nuclei, subparsec-scale maser observations reveal non-planar disk structures~\citep[e.g.,][]{Greenhill.1995.A&A, Greenhill.2003.ApJ, Miyoshi.1995.Natur,  Zhao.2018.ApJ,Zaw.2020.ApJ}.
Around stellar-mass black holes, many X-ray binaries exhibit long-period variability and quasi-periodic oscillations that have been interpreted as signatures of warp-induced precession~\citep[e.g.,][]{Priedhorsky.1987.SSRv, Smale.1992.ApJ, Stella.1998.ApJ, Ogilvie.2001.MNRAS, Kotze.2012.MNRAS, Ingram.2016.MNRAS}.

\subsection{Theory and Simulations}

We review here the theory and simulations of warped disks.
See \citet{Nixon.2016.LNP} for a more extensive review.

\subsubsection{Linear Warps}

For small (linear) warps, the character of the evolution depends on the relative magnitudes of the viscosity parameter $\alpha$ and the aspect ratio $H/r$.  
When $\alpha\gg H/r$, warps spread diffusively, whereas in the opposite limit they travel as waves. 
\citet{Papaloizou.1983.MNRAS} derived the linear equations in the diffusive regime and~\citet{Papaloizou.1995.ApJ} derived different equations that apply in the wave-like regime. 
More complicated equations have been derived that unify the two regimes~\citep{Martin.2019.ApJ, Dullemond.2022.MNRAS}.
Hydrodynamic simulations have found good agreement with these linear theories~\citep[e.g.,][]{Lodato.2007.MNRAS, Lodato.2010.MNRAS, Facchini.2013.MNRAS, Kimmig.2024.A&A, Fairbairn.2025.ApJ}.

An important prediction of linear theory is that a transiently warped disk flattens itself out very quickly.
For disks in the wave-like regime, as is likely the case for most protoplanetary disks, warps travel on a timescale of $r/H$ (in units of the orbital time), and damp on a timescale of $1/\alpha$~\citep{Lubow.2000.ApJ}.
Both of these times are typically much shorter than other timescales of interest, such as the disk lifetime or externally induced precession.

\subsubsection{Forced Warps}

Because their flattening timescale is so short,
observed warps are presumably not transient disturbances that are in the process of flattening themselves out.
Instead, they need to be maintained by external forcing, for example from planets, binary stars, or spinning black holes.
In this paper, we thus focus on {\it forced warps}.

Forced warps are simpler to analyze than freely evolving ones in at least two ways.
First, the inclination profile of a forced warp is nearly unique, depending primarily on the disk's background properties and its perturbers.
Second, for a forced warp the dichotomy between regimes disappears: the steady-state equations are the same in the diffusive and wave-like regimes (e.g., Section 6.2 of~\citealt{Dullemond.2022.MNRAS}).\footnote{
This is corroborated by Appendix~\ref{app:derivations}, where we derive the steady-state linear warp equations without any assumption on the relative magnitudes of
$\alpha$ and $H/r$.
}
 
The time evolution and steady warp profiles of forced disks in different configurations have been modeled semi-analytically~\citep[e.g.,][]{Lubow.2000.ApJ, Lubow.2002.MNRAS, Facchini.2013.MNRAS, Foucart.2014.MNRAS, Tremaine.2014.MNRAS}.
Many of these predictions have been tested with hydrodynamic simulations~\citep[e.g.,][]{Fragner.2010.A&A, Facchini.2013.MNRAS, Nealon.2015.MNRAS}.

\subsubsection{Nonlinear Warps and Disk Breaking}

When the warp is sufficiently strong, the linear equations break down. 
\citet{Ogilvie.1999.MNRAS} derived the equations for nonlinear warps in the diffusive regime. 
\citet{Ogilvie.2013.MNRAS} later re-derived these results in a simpler and clearer way by solving the hydrodynamics under a local approximation.
The resulting equations have been used in a variety of applications~\citep[e.g.,][]{Ogilvie.2013.MNRAS.b, Tremaine.2014.MNRAS, Dogan.2018.MNRAS, Paardekooper.2019.MNRAS, Aly.2024.MNRAS}.

More sophisticated descriptions of nonlinear warped disks have also been developed, including the affine model~\citep{Ogilvie.2018.MNRAS} and the nonlinear ring model~\citep{Fairbairn.2021.MNRAS}.
In this work, we shall largely follow the formulation of \citet{Ogilvie.2013.MNRAS}, which we call the Ogilvie--Latter equations.

Numerical simulations have confirmed various aspects of the nonlinear theory~\citep[e.g.,][]{Lodato.2010.MNRAS, Sorathia.2013.ApJ, Deng.2022.MNRAS, Kaaz.2023.ApJ, Kaaz.2025.ApJ}. 
Some of them also find that disks {\it break} when sufficiently torqued~\citep[e.g.,][]{Larwood.1996.MNRAS, Nixon.2012.ApJ, Nixon.2013.MNRAS, Zhu.2019.MNRAS, Liska.2021.MNRAS, Held.2024.MNRAS, Held.2026.MNRAS, Held.2026.arXiv}. 
Two different mechanisms for disk breaking have been proposed.
~\citet{Nixon.2012.MNRAS} and~\citet{Dogan.2018.MNRAS} propose that disk breaking is caused by an instability of the nonlinear Ogilvie-Latter equations.
It has alternatively been proposed that disk breaking is driven by external torques, with breaking occurring when the precession time is shorter than the warp-wave travel time~\citep[e.g.,][]{Nixon.2013.MNRAS, Zhu.2019.MNRAS, Martin.2020.ApJ, Rabago.2024.MNRAS}.
At present, the general criterion for disk breaking remains unclear.

Strongly warped disks exhibit a dramatic ``bouncing'' effect.
When the warp is sufficiently large, the scale height of the disk experiences enormous compressions and expansions twice per orbit~\citep{Ogilvie.2013.MNRAS, Fairbairn.2021.MNRAS.b}.
This bouncing has also been seen in hydrodynamic simulations~\citep{Kaaz.2023.ApJ}, in agreement with theoretical predictions~\citep{Fairbairn.2021.MNRAS.b, Kaaz.2025.ApJ}.
We shall see that bouncing is intimately connected to disk breaking.

The remainder of this paper is organized as follows. 
Section~\ref{sec:overview} describes how we set up a steady warp and defines inclination and warp.  
Section~\ref{sec:theory} reviews the theory of linear warps and compares it with a hydrodynamical simulation.  
Section~\ref{sec:linear-sim-U-G} defines sloshing and torque, which underlie the warp equations, and are needed for the nonlinear theory. 
Section~\ref{sec:nonlinear-theory} presents the nonlinear theory, which is summarized graphically in Figure~\ref{fig:unification}. 
Section~\ref{sec:nonlinsim} presents a suite of nonlinear simulations, including a disk that breaks, and compares against the nonlinear theory. 
Sections~\ref{sec:breaking-steady-state}--\ref{sec:epsilon} explore extensions: unbreaking disks, lowering viscosity, and incorporating the non-Keplerianity parameter.
We close with a discussion and conclusions.

\begin{figure*}[ht!]
    \epsscale{1.2}
    \plotone{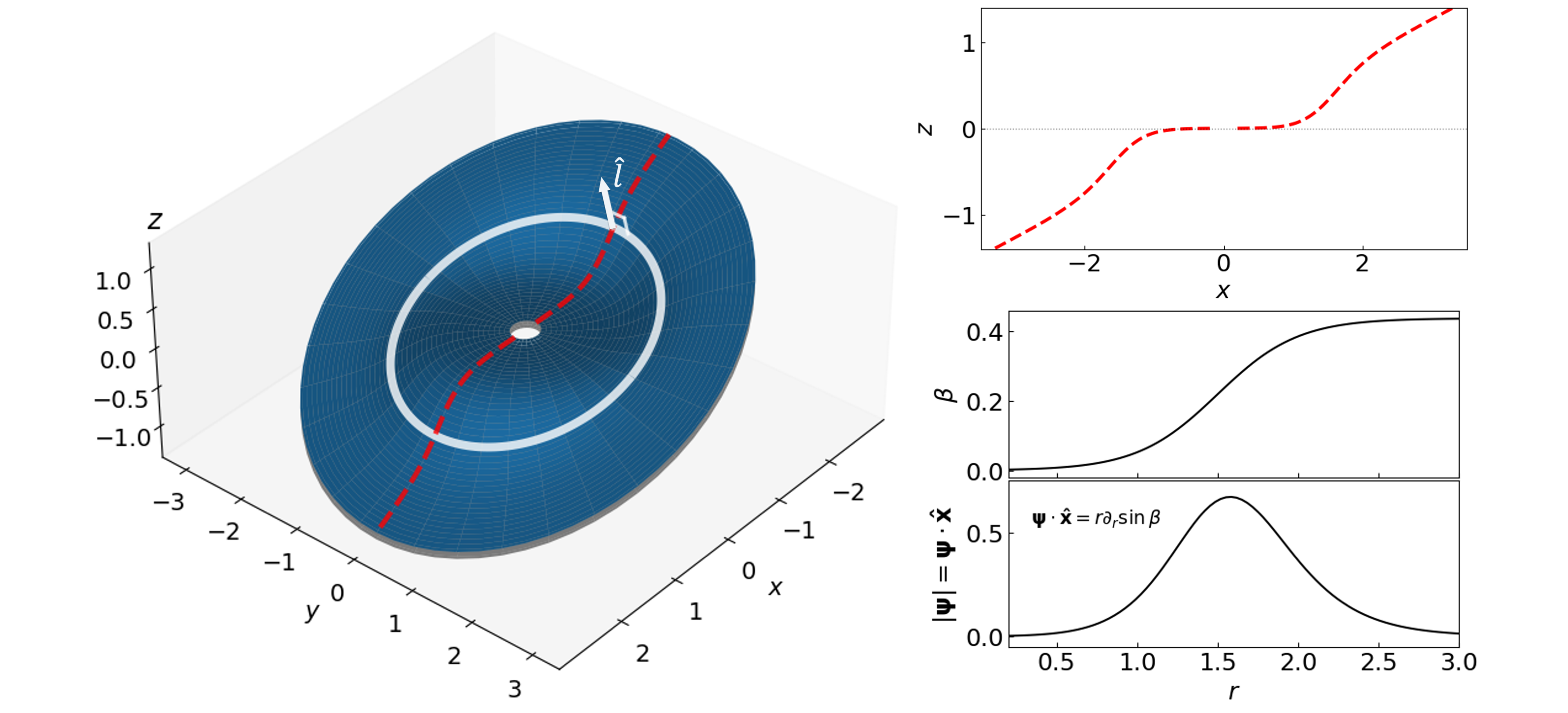}
    \caption{ 
    \textbf{Left:} Cartoon of a warped disk.
    In this example, there is a bend but no twist ($\gamma=0$).
    The red dashed curve traces the maximum $|z|$ at
    each radius.
    The white circle marks a fiducial radius, and the arrow $\vhat{l}$ is normal to the disk plane at that radius. 
    \textbf{Upper right:} 
    The same red dashed curve as in the left panel, shown in $x$-$z$ coordinates.
    \textbf{Lower right:}     
    Profiles of the inclination angle $\beta$ and the warp. 
    }
    \label{fig:theory-3d}
\end{figure*}

\section{Overview}
\label{sec:overview}

\subsection{Setup of a Steady Warp}

As described above, we seek to determine the inclination profile of a disk with a forced warp and to find whether a large enough warp breaks the disk.
In a realistic disk, a forced warp would be induced by perturbers, such as planets that torque the disk. 
But since we seek to focus on the dynamics within the disk, we do not explicitly model external torques.  
Instead, we simply hold the inner and outer edges of the disk at two different inclinations. 
We then allow the warp within the disk to adapt to those boundary conditions.  
As described in the introduction,
the time it takes the warp to adapt is short.
Thereafter, the warp reaches a quasi-steady state, which we call ``warp steady state.''
It is a quasi-steady state because, on timescales longer than the aforementioned warp-adjustment timescale, the surface density will evolve. 
As it does so, the warp steady state evolves in tandem.

Although our setup is artificial, it provides a clean laboratory for testing the disk's response to an arbitrary misalignment. 
By varying the outer inclination and other properties, such as the surface density profile and $\alpha$, we can explore linear and nonlinear warps and the onset of breaking.

\subsection{Inclination and Warp Profiles}

\label{subsec:param}

Our central goal is to predict inclination and warp profiles from theory and to compare the predictions with simulations.
We define the inclination and warp from the angular momentum vector per unit radius,
\begin{align}
    \label{eq-app:L-def0}
    \vec{L}(r) &\equiv r^2 \int \rho\, \vec{r}\times\vec{v}\, d\Omega \ ,
\end{align}
where $r$ is the distance to the central object, $d\Omega$ is the differential solid angle, and $\rho$ and $\vec{v}$ are the density and velocity fields.
The inclination is then specified by the unit normal
\begin{align}
\label{eq:l-hat}
    \vhat{l} &\equiv {\vec{L}}/{|\vec{L}|} \ .
\end{align}
In other words, the orientation of $\vec{L}$ defines that of the disk.
To express $\vhat{l}$ in terms of inclination angles, we take the reference plane to be at $z=0$ and parameterize the Cartesian components of $\vhat{l}$ as
\begin{align}
\label{eq:l_hat-beta-gamma}
    \vhat{l} = \left[\sin\beta\cos\gamma, \sin\beta\sin\gamma, \cos\beta\right] \ ,
\end{align}
which defines the inclination $\beta$ and the twist angle $\gamma$;
$\gamma$ is the same as the longitude of the ascending node, after shifting by $\pi/2$.
One may specify the inclination profile either by $\vhat{l}(r)$ or by $\{\beta(r),\gamma(r)\}$ together with a specification of the reference plane.
The ``warp'' is 
\begin{align}
    \vec{\psi} \equiv r\partial_r \vhat{l} \ .
    \label{eq:psidef}
\end{align}
A flat disk has $\vec{\psi}=0$, whether or not it is inclined. 
The warp includes both a ``bend'' (from $\partial_r\beta$) and a ``twist'' (from $\partial_r\gamma$).  
For the disks studied in this paper, the twist plays a subdominant role. 
Figure~\ref{fig:theory-3d} shows a cartoon of an untwisted warp.
For that case, the warp amplitude is the inclination derivative, $|\vec{\psi}|=|r\partial_r\beta|$.
Table~\ref{tab:vecs} catalogs the main vector profiles used in this paper.

\begin{table}[h!]
\centering
\begin{tabular}{llll}
\hline
\hline
\textbf{Vector} & \textbf{Definition} &\textbf{Name} & \textbf{Complex}  \\
\hline
$\vec{L}$
& Eq.~\eqref{eq-app:L-def0} & 
ang. mom. per unit $r$
& $-$ \\
$\vhat{l}$ & $\vec{L}/|\vec{L}|$ &  unit normal  &  $\tilde{\hat{l}}\approx \beta e^{i\gamma}$ 
\\
$\vec{\psi}$ & $r\partial_r \vhat{l}$ & warp
&
$\tilde{\psi}\approx r\partial_r \tilde{\vhat{l}}$ \\
$\vec{G}$  & Eq.~\eqref{eq:app-Gtot} &  torque & $-$\\ 
$\vec{G}_\perp$ &
$(1-\vhat{l}\vhat{l}\cdot )\vec{G}$& perp. torque & $\tilde{G}_\perp$ \\
$\vec{U}_\perp$ & $-\vec{G}_\perp/\sigma$& sloshing & $\tilde{U}$ \\
\hline
\end{tabular}
\caption{
Main vector profiles (i.e., vector functions of $r$) used in this paper. 
The complexified forms are used only in linear theory and for bridging to nonlinear theory.}
\label{tab:vecs}
\end{table}

\section{Linear Warps}
\label{sec:theory}

\subsection{Linear Equations of Motion}

In this paper, we focus on steady forced warps. 
We derive the time-independent linearized equations in Appendix~\ref{app:derivations}. 
We take the unperturbed disk to coincide with the $z=0$ plane and perturb the Navier--Stokes equations to linear order in inclination ($\beta$). 
We assume a globally isothermal equation of state and time independence (i.e., a ``warp steady state''; see Introduction), and adopt a~\citet{Shakura.1973.A&A} viscosity parameter $\alpha$.
For the perturbed variables, we take their azimuthal dependence to be $\propto e^{-i\phi}$ (i.e., a Fourier mode with $m=1$, corresponding to an inclined disk) and their vertical dependence to be the leading term in a Hermite expansion.
The resulting equations are 
\begin{align}
    (4\alpha + 2i\epsilon)\tilde{U} &= \tilde{\psi}
    \label{eq:eom1}
    \\
    \partial_r(\sigma \tilde{U}) &= 0
    \label{eq:eom2}
\end{align}
(Equations~\eqref{eq:eom1b}--\eqref{eq:eom2b}), where the complex-valued $\tilde{\psi}(r)$ and $\tilde{U}(r)$ are the linear perturbation variables, and the remaining quantities describe the background (flat) disk. 
The first of these, $\tilde{\psi}=\psi_x+i\psi_y$, is the ``complexified'' warp vector $\vec{\psi}$ (Equation~\eqref{eq:psidef}).\footnote{
For a generic vector $\vec{V}$, we denote its complexified representation $\tilde{V}\equiv V_x+iV_y$. Complexification depends on specifying a reference coordinate system. 
It is convenient for linear theory, where we may choose the reference plane to be that of the unperturbed disk.
\label{foot:cmpl}
}
In linear theory, i.e., to linear order in $\beta$, Equation~\eqref{eq:l_hat-beta-gamma} becomes $\vhat{l}\approx [\beta\cos\gamma,\beta\sin\gamma,1]$, which complexifies to $\tilde{\hat{l}}\approx\beta e^{i\gamma}$ (the complex inclination), and thus 
\begin{align}
\tilde{\psi}=r\partial_r \tilde{\hat{l}}\approx r\partial_r(\beta e^{i\gamma}).
\label{eq:psit}
\end{align}
The second perturbation variable, $\tilde{U}$, quantifies the amplitude of the radial velocity perturbations, often referred to as ``sloshing''~\citep[e.g.,][]{Dullemond.2022.MNRAS}.  
Both $\tilde{\psi}$ and $\tilde{U}$ are expressed in terms of the more primitive velocity amplitudes in Equations~\eqref{eq:psiU} and~\eqref{Upsi} in the Appendix.
For the background quantities, $\epsilon\equiv \kappa^2/\Omega^2 -1$ quantifies the departure of the epicyclic frequency $\kappa$ from the orbital frequency $\Omega$ (Equation~\eqref{eq:epsilon}), and we define 
\begin{align}
\label{eq:sigma}
    \sigma \equiv 2\pi \Sigma H^2 r^2 \Omega^2
\end{align}
in terms of the surface density ($\Sigma$), scale height ($H$), and angular velocity ($\Omega$). 
The properties of the background disk affect the warp profile only through $\sigma$, $\epsilon$, and $\alpha$. 
For the purposes of this paper, $\sigma$ may be thought of as a rescaled surface density, and $\epsilon$ generally plays a secondary role.
Equations~\eqref{eq:eom1}--\eqref{eq:eom2} are equivalent to Equations~(12) and (13) of \citet{Lubow.2000.ApJ}, after setting $\partial_t=0$ and dropping the external torque.

We describe the physics underlying Equations~\eqref{eq:eom1}--\eqref{eq:eom2} in detail in Section~\ref{sec:linear-sim-U-G}.
For the moment, we note that Equation~\eqref{eq:eom1} quantifies how the warp drives sloshing, while Equation~\eqref{eq:eom2} expresses angular momentum conservation, since $\sigma\tilde{U}$ is the torque (see Equation~\eqref{eq:glin}).

\subsection{Linear Solutions}
\label{sec:sollin}

Given an assumed surface density profile, and hence $\sigma(r)$, Equation~\eqref{eq:eom2} implies that $\tilde{U}\propto 1/\sigma$. 
Inserting this into Equation~\eqref{eq:eom1} gives the solution for the warp,
\begin{align}
\label{eq:complex-GW-lin}
   \tilde{\psi} &= \text{const}\times \frac{4\alpha + 2i\epsilon}{\sigma} \ .
\end{align}
For a {\it free} disk, whose boundaries are not externally torqued, the constant in Equation~\eqref{eq:complex-GW-lin} must vanish because $\sigma\tilde{U}$ is proportional to the torque, which vanishes at the boundaries.
The solution is then $\tilde{\psi}=0$, i.e., the steady disk must be a flat plate. 
In our setup, the inner and outer inclinations are externally imposed, and so the constant in Equation~\eqref{eq:complex-GW-lin} is determined by the difference between the inner and outer inclinations.
 
Equations~\eqref{eq:psit} and \eqref{eq:complex-GW-lin} imply that the (complex) inclination profile is
\begin{align}
\label{eq:complex-GW-integral}
    \beta e^{i\gamma}
    = \text{const} \times
    \int_{r_{\rm in}}^r
    \frac{4\alpha + 2i\epsilon(r')}{\sigma(r')}
    \frac{dr'}{r'} ,
\end{align}
where we assume without loss of generality that the inner inclination is $\beta=0$.
The constant in Equation~\eqref{eq:complex-GW-integral} is determined by setting the inclination at the outer edge to its prescribed value, which we denote by $\beta_{\rm out}$. (We set $\gamma_{\rm out}=0$, without loss of generality.) 

\begin{figure}[!t]
    \plotone{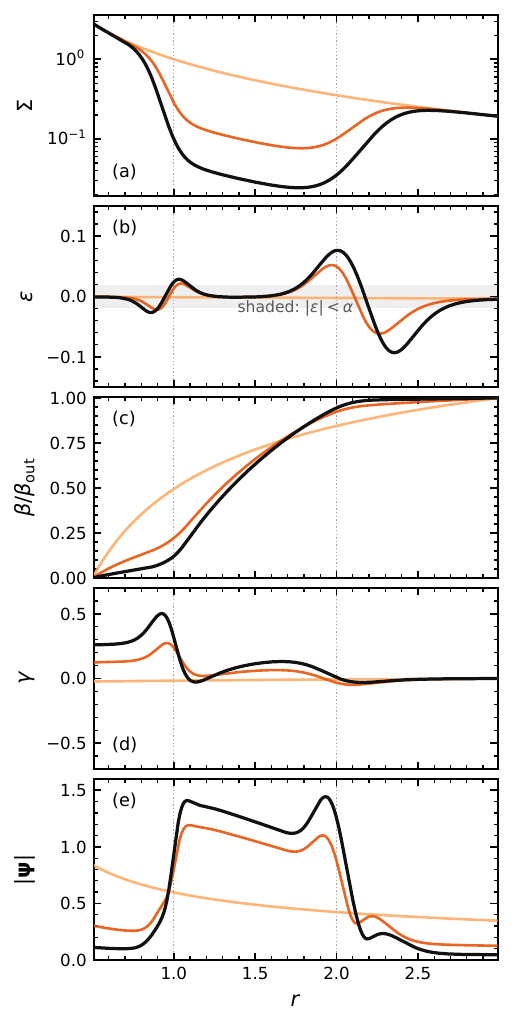}
    \caption{
    Linear steady-state warps for disks with different surface density profiles.
    {\bf Panel (a)}: Input surface density profiles; vertical dotted lines indicate roughly the edges of the density gap.
    {\bf Panel (b)}: Non-Keplerianity parameter $\epsilon$ calculated based on $\Sigma$.
    The shaded region indicates where $|\epsilon|<\alpha$.
    {\bf Panels (c)--(e)}: Inclination and warp profiles calculated from Equation~\eqref{eq:complex-GW-integral}.
    }
    \label{fig:simple-solutions}
\end{figure}

Figure~\ref{fig:simple-solutions} shows the inclination profiles obtained by using three different $\Sigma$ profiles in Equation~\eqref{eq:complex-GW-integral}.
We set the radial domain to
\begin{align*}
    0.5 < r < 3
\end{align*}
and adopt
\begin{align*}
    \alpha &= 0.019, \\
    H &= 0.02\times r^{3/2},
\end{align*}
where the latter is needed to calculate $\epsilon$ (Equation~\eqref{eq:eps2}).
In the linear limit, the inclination profile scales with $\beta_{\rm out}$; hence, we set the outer inclination to $\beta_{\rm out}=1$.

The light-orange curve in panel (a) shows a power-law surface density profile, $\Sigma\propto r^{-3/2}$. 
The resulting $\beta$ and $\gamma$ are shown in the same color in panels (c) and (d).  
The warp, shown in panel (e), is largest at the inner boundary.
In general, a power-law $\Sigma$ profile produces a warp that is largest at a boundary.

For our simulations below, it will prove convenient to keep the warp away from the domain boundaries in order to avoid unphysical boundary effects.
We will do this by imposing a gap.  
Equation~\eqref{eq:complex-GW-lin} shows that the warp is largest where $\sigma$ is smallest (ignoring $\epsilon$ temporarily).
Intuitively, a smaller surface density or sound speed means that the disk is weaker, so the disk bends primarily where it is weakest. 
In panel (a), we also show two $\Sigma$ profiles with gap depths of 0.2 (dark orange) and 0.05 (black).
The warp is now concentrated within the gaps, as shown in panels (c) and (e).
Imposing a gap introduces a minor complication: $\epsilon$ can get large at gap edges, as shown in panel (b). 
Nonetheless, as long as $|\epsilon|\ll \alpha$, as is true throughout most of the gap for the profiles shown, the effect of $\epsilon$ may largely be ignored.
In our simulations, we will focus attention on what happens within the gap. 
 
\subsection{Simulation of a Linear Warp}
\label{sec:linear-sim}

We simulate the 3D hydrodynamics of warped disks by using Athena++ \citep{Stone.2020.ApJS} to solve the Navier-Stokes equations for a globally isothermal, viscous disk in spherical polar coordinates ($r,\theta,\phi$).
Implementation details are presented in Appendix~\ref{app:simulation}.

\begin{figure*}[t!]
    \epsscale{1.05}
    \plotone{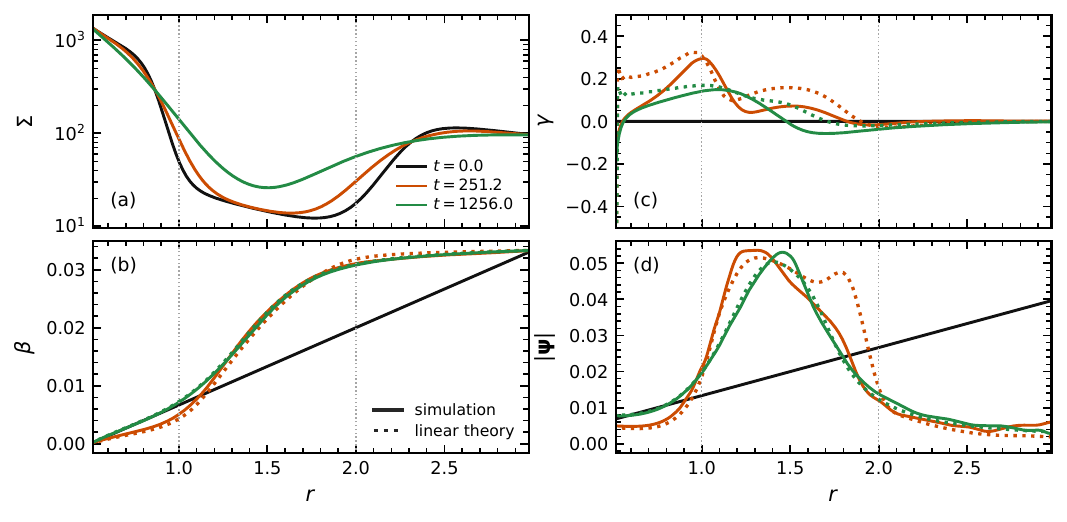}
    \caption{
    Snapshots of profiles in a weakly warped disk (simulation C03). 
    {\bf (a)} Surface density; {\bf (b) and (c)} inclination angles; 
     {\bf (d) }  warp magnitude.
    Solid curves represent simulation data, and dotted curves show the linear predictions (Equation~\eqref{eq:complex-GW-integral}), using the simulated
    $\Sigma$ and $\epsilon$.
    }
    \label{fig:simulation-linear-Sigma-l-psi}
\end{figure*}

\begin{table}[b]
\centering
\caption{
Simulation parameters. 
The upper table lists parameter values that are common to all runs.
The lower table summarizes run-specific parameters: the outer inclination $\beta_{\rm out}$, the half-width of the domain in $\theta$, and the number of grid points. 
As described in the text, C03 has a different initial inclination profile than the others. 
}
\label{tab:sims2}
\vspace{-1mm}
\begin{tabular}{lccc}
\hline\hline
$c_s$ &  $\alpha$& $r$-domain \\
\hline
  $0.02$ & 0.019 & $(0.5, 3.0)$\\
\hline
\end{tabular}
\\
\vspace{2mm}
\begin{tabular}{lcccccc}
\hline\hline
Name & $\beta_{\mathrm{out}}$  &  half-width
in $\theta$ & $(N_r,N_\theta, N_\phi)$  \\
\hline
C03   & 0.033 & 0.24 & $(256,256,260)$  \\
C10   & 0.10  & 0.74 & $(256,728,260)$  \\
C15   & 0.15  & \textquotedbl  &  \textquotedbl  \\
C20   & 0.20  & \textquotedbl &  \textquotedbl  \\
C30   & 0.30  & \textquotedbl &  \textquotedbl  \\
C40   & 0.40  & \textquotedbl &  \textquotedbl  \\
\hline
\black
\end{tabular}
\end{table}

Our simulation setup mimics that of Section~\ref{sec:sollin}: the initial surface density profile is the same as the black curve in Figure~\ref{fig:simple-solutions}, with a gap in the central region.
The inner inclination is held at zero, and we take the polar/$z$-axis of the simulation to be perpendicular to the inner disk (as in Figure~\ref{fig:theory-3d}).
The disk is then evolved with the inclinations at the inner and outer boundaries held fixed, which is implemented by (i) holding the densities in the ghost cells outside the boundaries at their initial values; and (ii) extrapolating velocities parallel to the plane of the disk from the active cells to the ghost cells (Equations~\eqref{eq:v_R-ghost}--\eqref{eq:v_z-ghost}).
In the present section, we hold the outer inclination at $\beta_{\rm out}=0.033\approx 2^\circ$, well within the linear regime. 
We analyze higher values of $\beta_{\rm out}$ in later sections.
Table~\ref{tab:sims2} lists the main simulation parameters.
The time unit is chosen so that the Keplerian angular frequency at $r=1$ is unity.

Simulation C03 is designed to verify the linear prediction for the inclination profile (Equation~\eqref{eq:complex-GW-integral}).
Initially, the inclination profile is chosen to rise linearly across the domain.
Snapshots of $\Sigma$, $\beta$, $\gamma$, and $|\vec{\psi}|$ at $t=0$ and two subsequent times are shown in Figure~\ref{fig:simulation-linear-Sigma-l-psi}.
We measure $\beta$, $\gamma$, and $|\vec{\psi}|$ from the simulations via Equations~\eqref{eq-app:L-def0}--\eqref{eq:psidef}, and we measure the surface density via the angle-average $ \Sigma =(2\pi r)^{-1}\int \rho r^2 d\Omega$.

The surface density evolution in panel (a) shows that the initial gap fills in viscously. 
The evolution of $\Sigma$ is virtually unaffected by the warp in this run, as we have confirmed by comparing with a zero-inclination disk. 
The viscous time across a distance $r$ is $t_{\rm vis}\approx \alpha^{-1}(r/H)^2r^{3/2}\approx 10^5 r^{1/2}$.
The evolution timescale of $\Sigma$ seen in Figure~\ref{fig:simulation-linear-Sigma-l-psi}(a) is shorter by a factor of around 100, due to the narrowness of the gap edges. 

\begin{figure}[t]
    
    \epsscale{1.1}
    \plotone{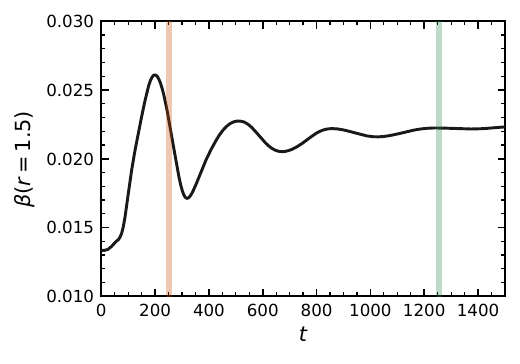}
    \caption{Time evolution of inclination at $r=1.5$ for simulation C03, showing damped oscillations on a timescale of $t\sim100$ before settling into a quasi-steady state.
    The vertical colored lines correspond to the snapshot times shown in Figure~\ref{fig:simulation-linear-Sigma-l-psi}. 
    }
    \label{fig:simulation-linear-beta-vs-time}
\end{figure}

The time for the inclination to reach its steady profile is much shorter than the $\Sigma$ evolution timescale. 
There are two relevant warp timescales~\citep{Lubow.2000.ApJ}: one associated with warp propagation ($\approx 2r/c_s=100r$) and the other with warp damping ($\approx\alpha^{-1}r^{3/2}=52r^{3/2}$). 
Figure~\ref{fig:simulation-linear-beta-vs-time} shows the time evolution of $\beta$ at the middle of the gap. 
The initial evolution exhibits a damped oscillation on a timescale of $\sim 100$, in agreement with the two warp timescales.
After that, the inclination evolves much more slowly, on the viscous timescale of $\Sigma$, suggesting that the disk is in a warp steady state. 
Therefore beyond a time of $\sim 100$, the steady warp theory described above should be applicable.  

Figure~\ref{fig:simulation-linear-Sigma-l-psi}(b) shows two snapshots of the inclination profile as solid curves.
The dotted curves represent the theoretical prediction, obtained from Equation~\eqref{eq:complex-GW-integral} using the instantaneous $\Sigma$ and $\epsilon$ (Equation~\eqref{eq:epsilon-2} with $\Omega = |\vec{L}|/(2\pi r^3\Sigma )$).
The theory is seen to agree well with the simulations. 

Panel (c) shows the measured and predicted $\gamma$ profiles.
The agreement between simulation and theory is adequate, although worse than for $\beta$. 
In linear theory, radial variation in $\gamma$ (twist) arises from $\epsilon$, i.e., from non-Keplerianity.
This can be seen from Equation~\eqref{eq:complex-GW-integral}, for which the integral is purely real when $\epsilon=0$.
The mismatch in panel (c) is likely due to an insufficiently accurate evaluation of $\epsilon$.
But since $\gamma$ has a subdominant effect on the warp (we find that neglecting $\gamma$ changes $|\vec{\psi}|$ by less than $10\%$ between $r=1.2$ and $1.8$), the discrepancy in panel (c) is not too concerning.

Panel (d) shows the warp magnitude $|\vec{\psi}|$, as calculated from the simulation. 
It agrees well with the linear theory prediction (dotted curves).

\section{Sloshing and Torque}
\label{sec:linear-sim-U-G}

\begin{figure}[t]
    \hspace*{-0.12\columnwidth}
    \epsscale{1.35}    
    \plotone{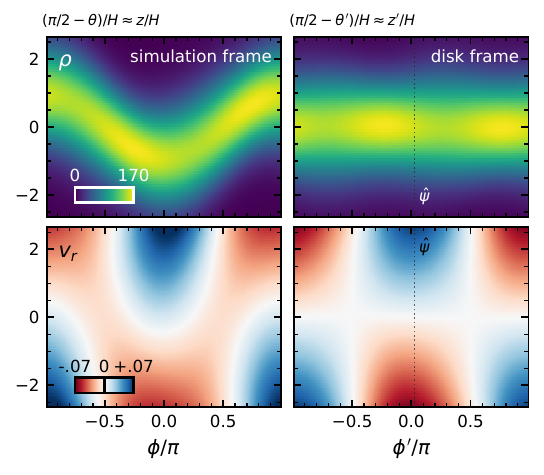}
    \caption{
    Cross-sections of density ($\rho$) and radial velocity ($v_r$), illustrating sloshing. 
    The figure shows cross-sections of simulation C03 at $r=1.5$ and $t=251.2$.
    {\bf Left:} $\rho$ and $v_r$ in the simulation frame.
    {\bf Right:} Same quantities in a rotated spherical coordinate system that is aligned with the disk at $r=1.5$.
    Specifically, we plot $\rho(\vec{r}')$ and $v_r(\vec{r}')$ with $\vec{r}' = R_y(\beta) R_z(\gamma)\vec{r}$, where $\vec{r}$ is the position vector in the simulation frame and $R_y$ and $R_z$ are rotation matrices about the $\vhat{y}$ and $\vhat{z}$ axes. 
    The vertical dotted line marks the azimuthal direction ($\phi'$) of $\vec{\psi}$.
    }
    \label{fig:simulation-linear-primitive-field}
\end{figure}

Having verified Equation~\eqref{eq:complex-GW-integral} against simulation results, here we verify Equations~\eqref{eq:eom1}--\eqref{eq:eom2}. 
This comparison both provides a deeper understanding of the theory and helps bridge to the nonlinear case (Sections~\ref{sec:nonlinear-theory} and~\ref{sec:nonlinsim}).

Equation~\eqref{eq:eom1} quantifies how a warp drives sloshing.  
A linear warp drives a velocity field
with spatial dependence  
\begin{align}
    v_r\approx {\rm Real}\left[2 \tilde{U} \Omega z e^{-i\phi} \right]
\label{eq:vrspace}
\end{align}
on a spherical shell at distance $r$ (Equation~\eqref{eq:vrU}), where $\tilde{U}$ is the complex amplitude in the linear theory equations, and we deliberately mix cylindrical and spherical coordinates.\footnote{
We use $v_r$ rather than $v_R$ because the former is unaffected by rotations on the sphere, or more precisely it transforms as a scalar. 
For example, an unwarped disk has $v_r=0$, but has $v_R\ne0$ if it is inclined.
} 
The $v_r$ (sloshing) field is shown in Figure~\ref{fig:simulation-linear-primitive-field}, which plots a cross-section of the $\rho$ and $v_r$ fields on a spherical shell at $r=1.5$ in simulation C03. 
In the left panels, these fields are plotted versus simulation-frame angles ($\theta$ and $\phi$).
The finite inclination at $r=1.5$ makes those fields appear distorted.
We remove this distortion in the right panels by transforming to a primed coordinate system that is aligned with the local $\vhat{l}$, as detailed in the caption.
The density in this rotated frame (top-right panel) closely resembles that of an unperturbed flat disk, except for a faint hint of an $m=2$ bouncing pattern, which is a nonlinear effect to be discussed later.
The radial velocity field $v_r$ exhibits sloshing (lower-right panel):
fluid at a fixed height above the local midplane (fixed $\theta'$) sloshes in and then out as it orbits the star (i.e., as $\phi'$ increases), as in Equation~\eqref{eq:vrspace}. 
The sloshing below the midplane is equal and opposite. 

The physical mechanism by which a warp drives sloshing is described in, e.g., Figure~1 of~\citet{Dullemond.2022.MNRAS}, and is briefly recapped here.
Consider two neighboring circular rings of fluid at different $r$, each with a vertical extent set by the scale height.
A warp means that the inner ring's midplane is tilted relative to the outer's.
Because the pressure is highest at the midplane, the inner will exert an outward pressure force from its tilted midplane, with a spatial pattern given by Equation~\eqref{eq:vrspace} in coordinates aligned with the outer ring.
Quantitatively, linear theory predicts that the amplitude of sloshing produced by a warp $\tilde{\psi}$ is $\tilde{U}=\tilde{\psi}/(4\alpha+2i\epsilon)$ (Equation~\eqref{eq:eom1}).
The small denominator arises from the near-resonance between the epicyclic and orbital frequencies~\citep{Papaloizou.1983.MNRAS}; 
i.e., the sloshing amplitude is infinite if the resonance is exact, but a nonzero $\alpha$ or $\epsilon$ detunes the resonance and regularizes the sloshing amplitude.

In order to verify the sloshing equation (Equation~\eqref{eq:eom1}) from simulations, one could extract the complex-valued $\tilde{U}$ from $v_r$ in the code by taking the Fourier-Hermite transform of Equation~\eqref{eq:vrspace} in the frame of the local $\vhat{l}$. 
However, we adopt a different route that requires measuring only a single vector at each $r$. 
This approach also generalizes more easily to the nonlinear case.
We define the perpendicular (i.e., in-plane) torque as
\begin{align}
\label{eq:G_perp}
    \vec{G}_{\perp}(r) &\equiv \left[\int \rho v_r \left(\vec{r}\times\vec{v}\right) r^2d\Omega 
    +\vec{F}_{\rm visc}
    \right]_{\perp} \\
\label{eq:G_perp_novis}
    &\rightarrow 
     \left[\int \rho v_r \left(\vec{r}\times\vec{v}\right) r^2d\Omega 
    \right]_{\perp},
\end{align}
where the $\perp$ subscript stands for the components of the vector that are perpendicular to $\vhat{l}$, i.e.,
$\vec{V}_\perp \equiv \vec{V} -\vhat{l}(\vhat{l}\cdot \vec{V})$ for a generic vector $\vec{V}$.
The quantity inside the square brackets in Equation~\eqref{eq:G_perp} is the total torque $\vec{G}$, which is composed of the advective flux of angular momentum and the viscous torque. 
We do not define $\vec{F}_{\textrm{visc}}$ explicitly because it contributes negligibly to $\vec{G}_\perp$, and as a result Equation~\eqref{eq:G_perp_novis} is the practical definition of $\vec{G}_{\perp}$ that we adopt in the main text.

We show in Appendix~\ref{app:vectors} that, in linear theory, the ``complexified'' perpendicular torque is 
\begin{align}
\tilde{G}_\perp&\equiv \ 
   (\vhat{x}+i\vhat{y})\cdot\vec{G}_{\perp} 
   \\
   &=-\sigma \tilde{U} \label{eq:glin}
\end{align}
(Equation~\eqref{eq:gder}), where $\tilde{U}$ is the amplitude of $v_r$, as given by Equation~\eqref{eq:vrspace}.
This relation, however, holds only in the linear regime.
In the nonlinear regime, $v_r$ no longer has the form of Equation~\eqref{eq:vrspace}, and thus $\tilde{U}$ is not well-defined. 
In order to handle all regimes, we introduce a new vector $\vec{U}_\perp$, defined from $\vec{G}_\perp$ via
\begin{align}
    \vec{U}_\perp\equiv -\vec{G}_\perp /\sigma . 
    \label{eq:newuperp}
\end{align}
Because $\vec{U}_\perp$ will play an important role below, we elaborate on its meaning.\footnote{
\label{foot:qpsi}
Our $\vec{U}_\perp$ is closely related to the $Q$ coefficients employed by~\citet{Ogilvie.2013.MNRAS}, which are defined as the components of the total ``internal'' (i.e., non-$\dot{M}$) torque:
\begin{align}
    \vec{G}^{\textrm{in}} \equiv
    \vec{G}-\dot{M}h\vhat{l}
    =-\sigma \left( Q_1\vhat{l} + Q_2\vec{\psi} + Q_3\vhat{l}\times\vec{\psi} \right),
\end{align}
(where $h$ here is the specific angular momentum; see Appendix~\ref{app:nonlinear} for its definition and further details.)
It follows that
\begin{align}
    \vec{U}_\perp =  Q_2\vec{\psi} + Q_3\vhat{l}\times\vec{\psi}  \ . \label{eq:uq}
\end{align}
}
First, in the linear limit, its complexified form is $\tilde{U}$.
Thus in the linear limit $|\vec{U}_\perp|$ specifies the amplitude of the sloshing field, and the direction of $\vec{U}_\perp$ lies in the plane of the disk (perpendicular to $\vhat{l}$), pointing in the direction where $v_r$ is maximally positive above the midplane.\footnote{ 
For example, in the lower-right panel of Figure~\ref{fig:simulation-linear-primitive-field}, the direction of $\vec{U}_\perp$ is at $z'=0$ and $\phi'$ at the peak of the colormap, where $\phi'/\pi$ is slightly positive. 
Equation~\eqref{eq:eom1} predicts that this direction is nearly the same as that of $\vec{\psi}$ (since here $|\epsilon|\ll\alpha$), as is seen to be the case in the figure. }
In the nonlinear regime, we will continue to define $\vec{U}_\perp$ from Equation~\eqref{eq:newuperp}, although it will then only serve as a qualitative proxy for the amplitude and direction of sloshing motions.  

In terms of $\vec{U}_\perp$, the linearized equations of motion (Equations~\eqref{eq:eom1}--\eqref{eq:eom2}) may be written in vectorial form: 
\begin{align}
4\alpha\vec{U}_\perp + 2\epsilon\vhat{l} \times \vec{U}_\perp&= \vec{\psi} \ ,\label{eq:eom1v} \\
\partial_r  \vec{G}_\perp &= 0 \ .
\label{eq:eom2v}
\end{align}
One may verify that these are equivalent to Equations~\eqref{eq:eom1}--\eqref{eq:eom2} by taking their dot products with $\vhat{x}+i\vhat{y}$ and using $\tilde{G}_\perp \equiv (\vhat{x}+i\vhat{y})\cdot \vec{G}_\perp$, and similarly for $\tilde{\psi}$. 
Henceforth, we will work solely with vectors, rather than with complex numbers, and consider Equations~\eqref{eq:eom1v} and~\eqref{eq:eom2v} to be the fundamental linear equations, along with the definition in Equation~\eqref{eq:newuperp}.

\begin{figure}[t]
    \hspace*{-0.08\columnwidth}
    \epsscale{1.25}
    \plotone{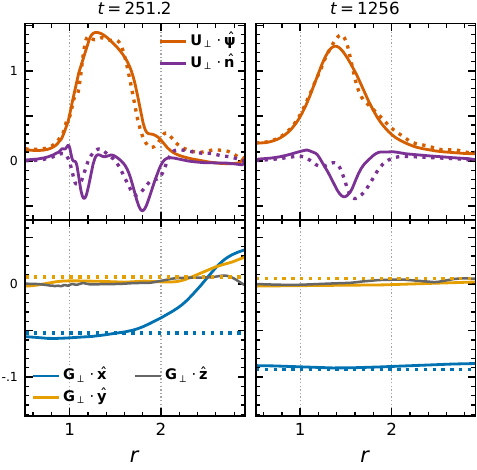}
    \caption{
    Sloshing and torque in simulation C03.
    {\bf Top:} Components of $\vec{U}_{\perp}\equiv-\vec{G}_{\perp}/\sigma$, projected onto the $\vhat{\psi}\equiv\vec{\psi}/|\vec{\psi}|$ and $\vhat{n}\equiv\vhat{l} \times \vhat{\psi}$ directions.
    Left and right panels are at two different times.
    Solid curves show the simulated $\vec{U}_{\perp}$ profiles
    and dotted curves are the right-hand side of Equation~\eqref{eq:Uinv}, with $\epsilon$ based on the measured $\Sigma$ profile. 
    {\bf Bottom:} Cartesian components of $\vec{G}_{\perp}$ in the simulation frame. 
    Solid curves show simulation results,
    and dotted lines are from the linear prediction 
    based on the measured $\Sigma$ profile.
    }
    \label{fig:simulation-linear-G-Q2-Q3}
\end{figure}

In the next section, we will use Equations~\eqref{eq:eom1v}--\eqref{eq:eom2v} as a stepping stone to the nonlinear theory.
Here, we use them as our means to verify the linear equations in simulation C03. 
In order to verify Equation~\eqref{eq:eom1v}, we first invert it:
\begin{align}
\label{eq:Uinv}
    \vec{U}_{\perp} &= \frac{\alpha}{4\alpha^2 + \epsilon^2} \vec{\psi} \  - \ \frac{\epsilon}{2\left(4\alpha^2 + \epsilon^2\right)} \vhat{l}\times\vec{\psi} \ ,
\end{align}
and then measure both sides of this equation. 
For the left-hand side, we measure $\vec{G}_\perp$ from Equation~\eqref{eq:G_perp_novis}, and thence $\vec{U}_\perp=-\vec{G}_\perp/\sigma$.
For the right-hand side, we measure $\vhat{l}$ and $\vec{\psi}$ from Equations~\eqref{eq:l-hat} and~\eqref{eq:psidef}. 
The top panels of Figure~\ref{fig:simulation-linear-G-Q2-Q3} demonstrate that the two sides of Equation~\eqref{eq:Uinv} agree. 
The bottom panels show that $\vec{G}_{\perp}$ in simulation C03 (solid) is indeed nearly constant with radius, as implied by Equation~\eqref{eq:eom2v}.
The discrepancy at $r \gtrsim 2$ in the early snapshot (bottom-left panel) indicates that the outer disk has not yet fully relaxed into a warp steady state.
The dotted lines in the bottom panels show the prediction from linear theory, which is obtained from evaluating the constant in Equation~\eqref{eq:complex-GW-integral}, as described below that equation.  
The agreement is very good. 
The $\vhat{z}$ component of $\vec{G}_\perp$, which should be zero in linear theory, is indeed very small, as shown by the gray curves in the bottom panels.

\section{Nonlinear Theory and Disk Breaking}
\label{sec:nonlinear-theory}

When the warp is sufficiently large, linear theory breaks down.
We shall show that nonlinear behavior sets in at $|\vec{\psi}|\sim\sqrt{\alpha}$, and that the disk breaks when the warp significantly exceeds that threshold.\footnote{
The linear theory derived in Appendix~\ref{app:derivations} is linear in inclination angles. 
However, the true nonlinearity parameter must depend on the derivative of those angles, i.e., on the warp, because adding a constant inclination has no effect. } 

\begin{figure*}[t]
    \hspace*{-0.12\columnwidth}
    \epsscale{1.2}
    \plotone{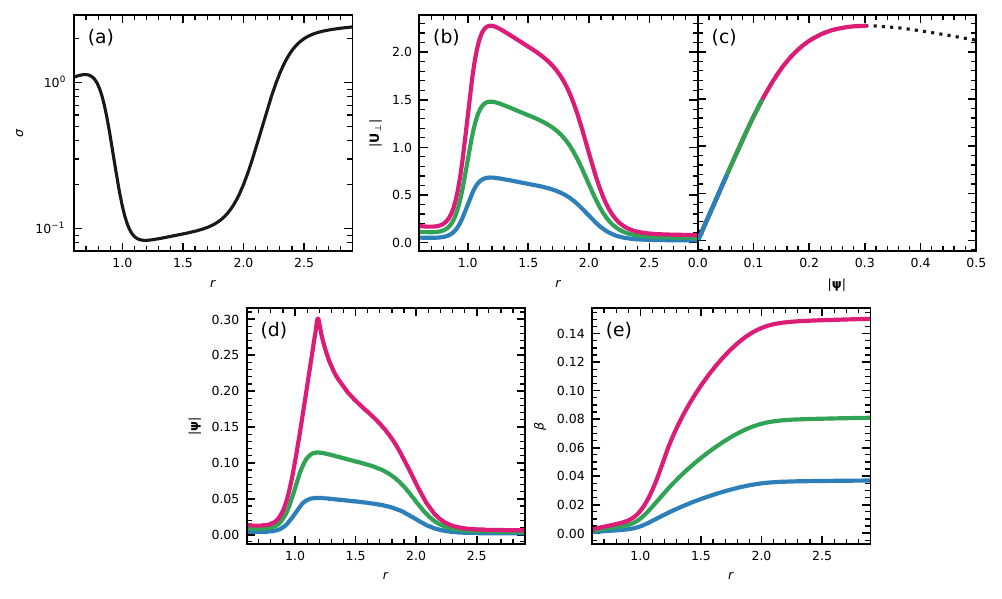}
    \caption{
    Graphical solutions to the nonlinear warp equations. 
    {\bf (a)} Scaled surface density profile (Equation~\eqref{eq:sigma}), with arbitrary normalization.
    {\bf (b)} Profiles of $|\vec{U}_{\perp}|=|\vec{G}_{\perp}|/\sigma$, generated from panel (a) for three constant values of $|\vec{G}_{\perp}|$.
    {\bf (c)} \citet{Ogilvie.2013.MNRAS}'s relation between $|\vec{U}_{\perp}|$ and $|\vec{\psi}|$ (Equation~\eqref{eq:ufunc}), which we refer to as the Ogilvie-Latter function.
    The colored segments match those in panel (b).
    The lower portions of the pink and green curves are hidden in this panel.
    {\bf (d)} Profiles of $|\vec{\psi}|$ obtained by matching $|\vec{U}_{\perp}|$ between panels (b) and (c).
    {\bf (e)} Inclination profiles. 
    }
    \label{fig:unification}
\end{figure*}

Nonlinear theories of various degrees of sophistication have been presented in a number of works~\citep[e.g.,][]{Ogilvie.1999.MNRAS, Ogilvie.2013.MNRAS, Ogilvie.2018.MNRAS, Fairbairn.2021.MNRAS.b}.
Here we describe an approximate nonlinear theory based on~\citet{Ogilvie.2013.MNRAS}, which leads to a simple description of nonlinearity and breaking. 
We incorporate nonlinearity by generalizing Equations~\eqref{eq:eom1v}--\eqref{eq:eom2v}, while continuing to define $\vec{U}_\perp=-\vec{G}_\perp/\sigma$. 
To generalize the sloshing equation (Equation~\eqref{eq:eom1v}), one must model nonlinear hydrodynamics.
We follow~\citet{Ogilvie.2013.MNRAS}, who find the response of a disk to a fixed warp by working in a local shearing-box setup and postulating the vertical spatial structure for the four dependent variables (the three velocity components and the density).
The disk dynamics is thereby reduced to four coupled ordinary differential equations (ODEs).
The independent variable is time, which maps directly to the azimuthal angle ($\phi'$ in Figure~\ref{fig:simulation-linear-primitive-field}).
The equations are nonlinear, but since they are ODEs, they are simple to integrate numerically and analyze.
The solutions are periodic in $\phi'$ after initial transients are discarded.
In practice, we follow~\citet{Ogilvie.2013.MNRAS} in finding the transient-free solutions with a shooting method.
There are only three parameters in the~\citet{Ogilvie.2013.MNRAS} equations: $|\vec{\psi}|$, $\alpha$, and $\epsilon$, with $\epsilon$ typically playing a subdominant role in our simulations.  
\citet{Ogilvie.2013.MNRAS} show how to use the numerical solutions to calculate the torque, and thence $Q_2$ and $Q_3$, in their Equation~(92), which provides $\vec{U}_\perp$ via Equation~\eqref{eq:uq}.
The procedure described above replaces the linear sloshing equation with a simple-to-determine function
\begin{align}
\vec{U}_\perp(\vec{\psi}) \ ,
\label{eq:ufunc}
\end{align}
which we refer to as the Ogilvie--Latter function. 
To linear order in $\vec{\psi}$, Equation~\eqref{eq:ufunc} reduces to Equation~\eqref{eq:Uinv}.
However, for larger $|\vec{\psi}|$, $\vec{U}_\perp(\vec{\psi})$ deviates from linearity, as shown in Figure~\ref{fig:unification}(c) below. 
The Ogilvie-Latter function is affected by the parameters $\alpha$ and $\epsilon$, but not by $h$. 

The second linear equation, $\partial_r\vec{G}_\perp=0$ (Equation~\eqref{eq:eom2v}), cannot hold nonlinearly, because it does not keep $\vec{G}_\perp$ perpendicular to $\vhat{l}$. 
For the purposes of this paper, in which the twist is usually subdominant relative to the bend (because we focus on regions where $|\epsilon|\lesssim \alpha$), it suffices to take the second nonlinear equation to be
\begin{align}
\label{eq:dGdr-norm}
    \partial_r|\vec{G}_{\perp}|=0 \ .
\end{align}
But for a more general disk that both bends and twists, the natural extension of Equation~\eqref{eq:eom2v} is $P_\perp\partial_r\vec{G}_\perp=0$, where the operator $P_\perp\equiv 1-\vhat{l}\vhat{l}\cdot$ projects vectors into the plane perpendicular to $\vhat{l}$, or equivalently
\begin{align}
\label{eq:dGdr-vec}
    r\partial_r\vec{G}_{\perp} &=- \vhat{l} 
    \left(\vec{\psi} \cdot\vec{G}_{\perp}\right)
    \ .
\end{align}
This equation describes the parallel transport, along the path that $\vhat{l}(r)$ traces on the unit sphere, of a vector $\vec{G}_\perp$ tangent to the sphere.
Equation~\eqref{eq:dGdr-vec} enforces both Equation~\eqref{eq:dGdr-norm} and perpendicularity (or more precisely enforces $\partial_r(\vhat{l}\cdot\vec{G}_\perp)=0$).
In Appendix~\ref{app:nonlinear}, we show directly from the exact equations that Equation~\eqref{eq:dGdr-vec} follows after dropping terms whose relative size is $O(|\vec{\psi}|^2)$ and $O(\alpha^2)$, and hence are generically small.

Figure~\ref{fig:unification} illustrates the consequences of the simplified nonlinear equations (Equations~\eqref{eq:ufunc} \&~\eqref{eq:dGdr-norm}).
We set the scaled surface density to the profile shown in panel (a), which is the same as our fiducial case (black curve in Figure~\ref{fig:simple-solutions}). 
Panel (b) uses the fact that $|\vec{G}_\perp|$ is constant to construct profiles of $|\vec{U}_{\perp}|= |\vec{G}_{\perp}|/\sigma$, for three arbitrarily chosen values of that constant. 
Panel (c) shows the Ogilvie--Latter function $|\vec{U}_\perp|$-vs-$|\vec{\psi}|$ (Equation~\eqref{eq:ufunc}), with our fiducial $\alpha=0.019$ and $\epsilon\rightarrow 0$ for simplicity.\footnote{ 
By setting $\epsilon=0$, we make a modest error at the edges of the gap.
Neglecting $\epsilon$ allows us to assume that the twist is small everywhere ($\gamma=0$), in which case it suffices to take the torque equation to be $\partial_r|\vec{G}_\perp|=0$.
In order to account for the twist, the nonlinear torque equation (Equation~\eqref{eq:dGdr-vec}) would have to be integrated.
We quantify the corrections due to finite $\epsilon$ in Section~\ref{sec:epsilon}.
} 
Panel (d) is the key step:
at each radius, we take $|\vec{U}_{\perp}|$ from panel (b) and use the relation in panel (c) to determine $|\vec{\psi}|$.
Panel (e) then integrates the warp to obtain the inclination profile.

The graphical procedure just outlined produces the steady inclination profiles.
Each profile corresponds to a given value of the constant $|\vec{G}_{\perp}|$, which maps to a value of $\beta_{\rm out}$. 
As $|\vec{G}_{\perp}|$ increases, so does $\beta_{\rm out}$.
However, there is a limit to how big $|\vec{G}_{\perp}|$ can be, because the $|\vec{U}_{\perp}|$-vs-$|\vec{\psi}|$ curve exhibits a maximum (panel c).
This maximum is closely connected to breaking. 
To see this, note that increasing the constant $|\vec{G}_{\perp}|$ raises the entire $|\vec{U}_{\perp}|$ profile in panel (b).
The limiting profile is the pink one, because its maximum reaches the maximum value allowed by the relation in panel (c).
Increasing $|\vec{G}_{\perp}|$ any further would require $|\vec{U}_{\perp}|$ to exceed this maximum, which is impossible.
One can nevertheless obtain larger $\beta_{\rm out}$, while keeping $|\vec{G}_{\perp}|$ below the pink threshold, by placing part of the disk within the high-$|\vec{\psi}|$ branch of the relation in panel (c). 
Those kinds of solutions are pathological, as they require a sudden transition between the low- and high-$|\vec{\psi}|$ branches.  
Moreover, there are an infinite number of possible pathological solutions. 
In the simulations presented below, we show that when $\beta_{\rm out}$ significantly exceeds that of the pink profile in panel (e) (i.e., $\beta_{\rm out}\gtrsim 0.15$), the profile indeed becomes pathological: it breaks into two nearly flat plates. 
\citet{Dogan.2018.MNRAS} find a similar result, albeit with a different approach. 
See Section~\ref{sec:discussion} for further discussion of \citet{Dogan.2018.MNRAS}.

\section{Nonlinear Simulations}
\label{sec:nonlinsim}

\subsection{From Nonlinear to Breaking}

We test the nonlinear theory just presented with a suite of hydrodynamical simulations. 
In the previously discussed simulation (C03), the outer inclination is $\beta_{\rm out}=0.033$. 
Here we examine five additional simulations with higher $\beta_{\rm out}=\{0.1, \ 0.15, \ 0.2, \ 0.3$, and $0.4\}$.
These are called C10, C15, C20, C30, and C40, respectively. 
Other parameters for these simulations are listed in Table~\ref{tab:sims2}. 
Their setup is nearly the same as for C03, except that they are initialized with the prediction from the linear warp equations, in order to reach steady state more quickly. 
See Appendix~\ref{app:simulation-initial} for the initialization procedure.

For linear warps, $|\vec{U}_\perp|$ is proportional to $|\vec{\psi}|$ (Equation~\eqref{eq:eom1} or~\eqref{eq:eom1v}). 
Nonlinear behavior commences when this proportionality begins to break down.  
Figure~\ref{fig:unification}(c) shows that this occurs at $|\vec{\psi}|\gtrsim 0.3$, for our chosen value of $\alpha=0.019$. 
From panel (e) of that figure, we expect that to occur when $\beta_{\rm out}\gtrsim 0.15$.
Hence, by using $\beta_{\rm out}$ up to 0.4, the simulations presented here span the range from linear to very nonlinear.

\begin{figure}[t]
    \epsscale{1.1}
    \plotone{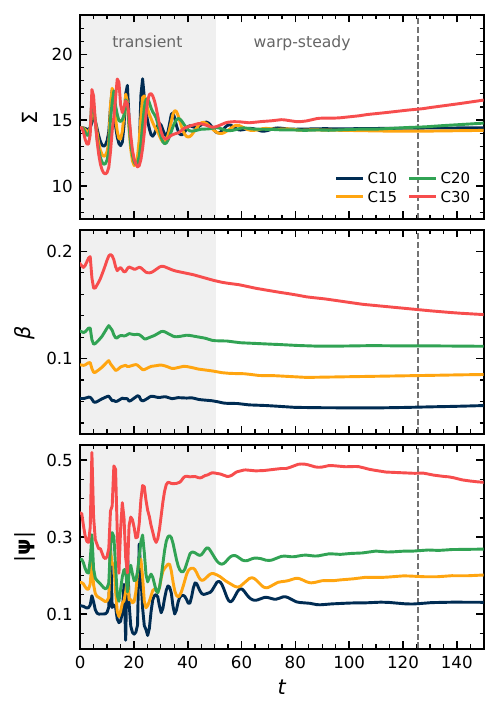}
    \caption{
    Time evolution of the surface density $\Sigma$, inclination $\beta$, and warp amplitude $|\vec{\psi}|$ at $r=1.5$ in simulations C10 to C30.
    The vertical dashed lines mark $t=125.6$, at which we analyze the snapshots in Figures~\ref{fig:nonlinear-simulation-summary1} and~\ref{fig:nonlinear-torque} to~\ref{fig:simulation-mid-Mdot}.  
    }
    \label{fig:simulation-mid-time}
\end{figure}

\begin{figure}[t!]
    \centering  
    \epsscale{1.1}
    \plotone{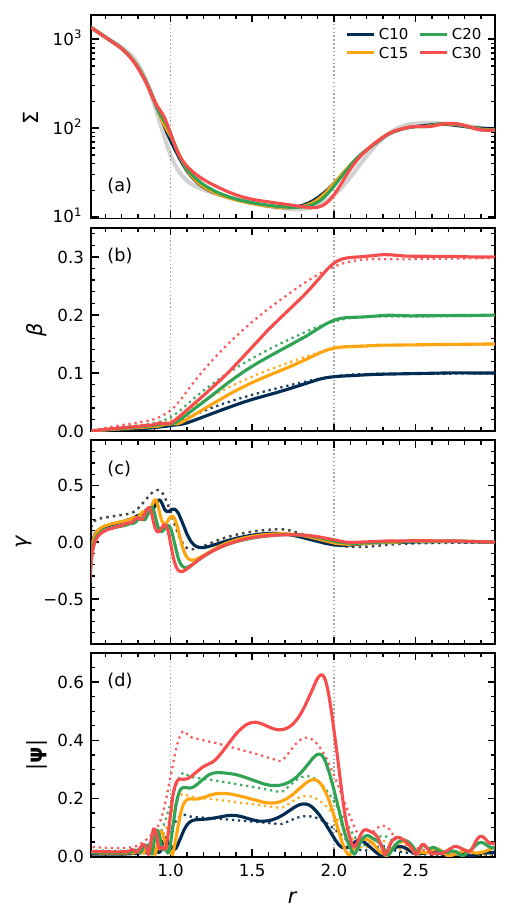}
    \caption{
    Surface density $\Sigma$, inclination $\beta$, twist angle $\gamma$, and warp amplitude $|\vec{\psi}|$ in simulations C10 to C30 at $t=125.6$. 
    Solid curves show the simulations; the gray curve in panel (a) shows the initial density profile, while the dotted curves in panels (b)–(d) show the linear-theory predictions. 
    In panel (c), the predictions for the four runs are the same and therefore appear as a single dotted curve.
    The predictions use the initial $\Sigma$ and $\epsilon$ profiles.
    Within the gap, most of the warp  ($>95\%$) is due to the bend, rather than the twist; i.e., $(r \partial_r \beta)^2 / |\vec{\psi}|^2 > 0.95$.
    }
    \label{fig:nonlinear-simulation-summary1}
\end{figure}

We focus first on the C10 to C30 runs, because C40 behaves qualitatively differently---it breaks.
Figure~\ref{fig:simulation-mid-time} shows the time evolution of $\Sigma$, $\beta$, and $|\vec{\psi}|$ at $r=1.5$ for these runs.
In all cases, an initial transient decays on a timescale $t\sim 50$, after which the disk enters a quasi-steady state.
The subsequent evolution is much slower.
We therefore treat the disks at $t>100$ as being in  warp
steady state and focus the remaining analysis on the snapshots at $t=125.6$. 
Run C30 continues to evolve modestly beyond that time, driven by its gap being filled in. 

Figure~\ref{fig:nonlinear-simulation-summary1} shows radial profiles at $t=125.6$.
As $\beta_{\rm out}$ increases, the warp amplitude grows, while remaining concentrated within the gap. 
Linear theory, shown in the dotted curves, provides a good approximation for $|\vec{\psi}|$ in C10, but the approximation worsens with increasing $\beta_{\rm out}$.
Figures~\ref{fig:simulation-mid-time} and~\ref{fig:nonlinear-simulation-summary1} establish that runs C10 to C30 produce smooth quasi-steady inclination profiles. 
By run C30, the deviation from linear theory is substantial.  
Nevertheless, in all of these runs the disk remains unbroken.

\begin{figure*}[t!]
    \begin{minipage}[c][0.45\textwidth][c]{0.50\textwidth}
    \centering
    \includegraphics[width=\linewidth]{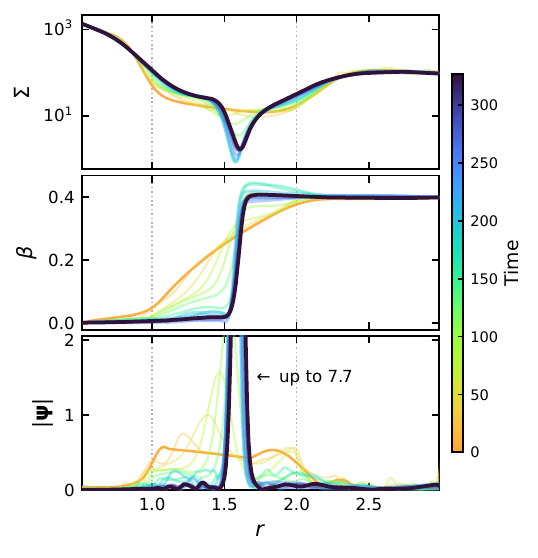}
    \end{minipage}
    \hfill
    \begin{minipage}[c][0.52\textwidth][c]{0.48\textwidth}
    \centering
    \includegraphics[width=\linewidth]{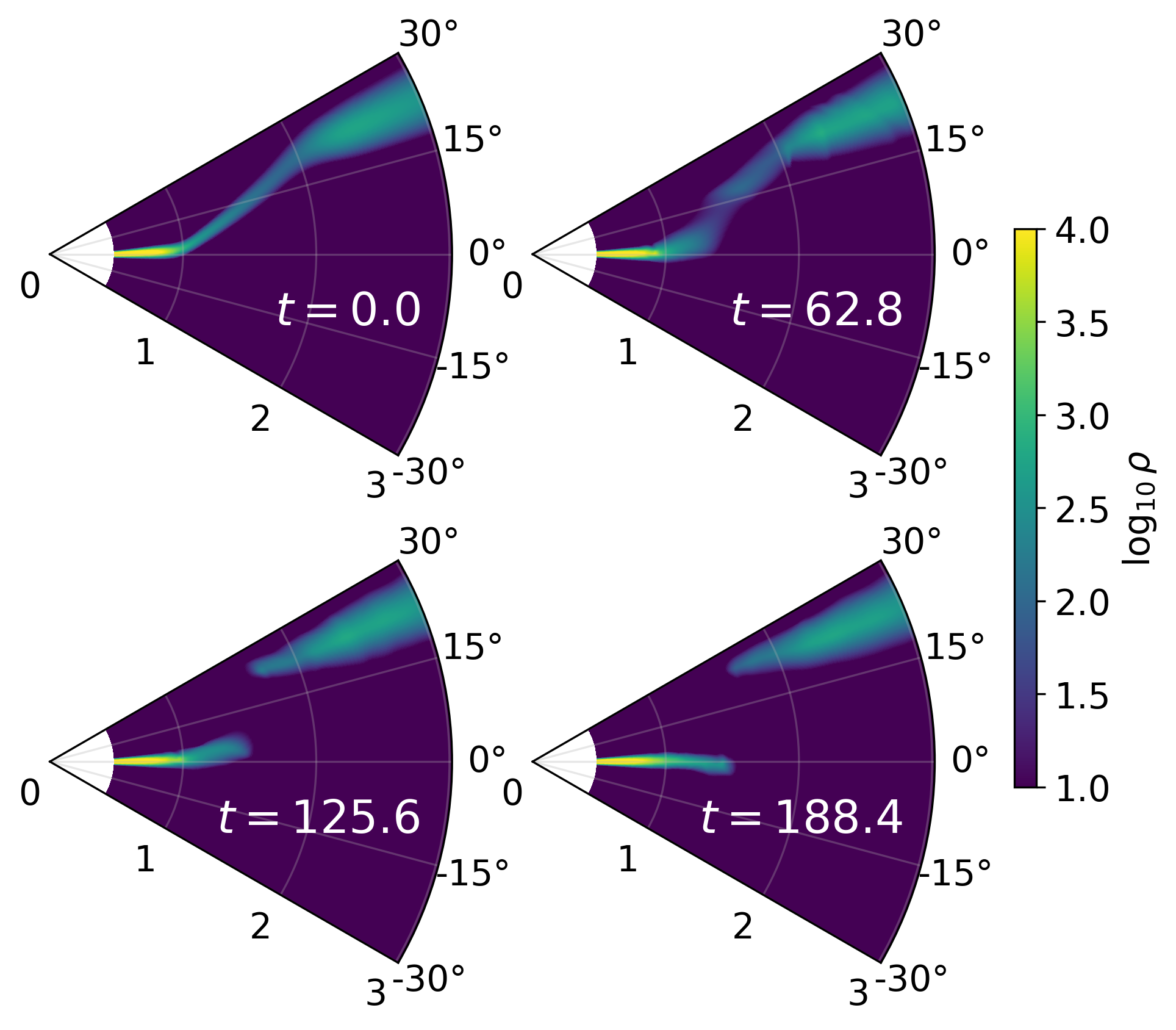}
    \end{minipage}
    \caption{
    Disk breaking in the $\beta_{\rm out}=0.4$ simulation (C40).
    \textbf{Left:} Time evolution of the radial profiles of $\Sigma$, $\beta$, and $|\vec{\psi}|$.
    The $\beta$ profiles approach a step function, and the warp is highly concentrated at the break.  
    The surface density develops a deep gap at the break point.
    \textbf{Right:}
    Cross-sections at $\phi=0$ of the density at selected times.
    The disk begins with a continuous warp, but the inner and outer regions gradually flatten, eventually forming two disjoint planes.
    }
    \label{fig:nonlinear-simulation-summary2}
\end{figure*}

In run C40, the disk breaks into two nearly flat, mutually inclined plates (Figure~\ref{fig:nonlinear-simulation-summary2}).
The inclination profile evolves into a step function (middle-left panel), with the inner disk remaining close to $\beta=0$ and the outer disk to $\beta=0.4$.
Nearly the entire change in inclination is confined to a narrow radial interval at around $r=1.6$, which we consider as the point of the break.
The warp amplitude develops a sharp peak at the break and remains small throughout both plates(lower-left panel).
The surface density develops a narrow deep gap at the same radius (upper-left panel), which aids the break by making the disk softer there.
The two plates do not precess. 
The warp in run C40 is dramatically different from that in the other runs, where the inclination increases gradually across the gap. 
The right panel of Figure~\ref{fig:nonlinear-simulation-summary2} shows side-view snapshots of the density field.
Breakage happens between $t=62.8$ and $125.6$.  
The inner and outer plates are disconnected everywhere except at two points---their mutual nodes. 
We find that mass accretes inward, from the outer plate to the inner, through the nodes (see below). 

The breaking process shown in C40 is qualitatively consistent with the analysis in Section~\ref{sec:nonlinear-theory}.
There, we argued that breaking occurs when the imposed misalignment is too large for the disk to support a continuous steady-state solution. 
Quantitatively, however, the critical $\beta_{\rm out}$ differs between simulations and theory.
Figure~\ref{fig:unification}(e) suggests that breaking should occur in our fiducial disk once $\beta_{\rm out}$ reaches $0.15$, whereas the simulations show that the transition occurs between $\beta_{\rm out}=0.3$ and $0.4$.
We partially explain this discrepancy in Section~\ref{sec:epsilon}.

\begin{figure*}[t!]
    \centering

    \begin{minipage}[c]{0.45\textwidth}
        \centering
        \includegraphics[width=\linewidth]{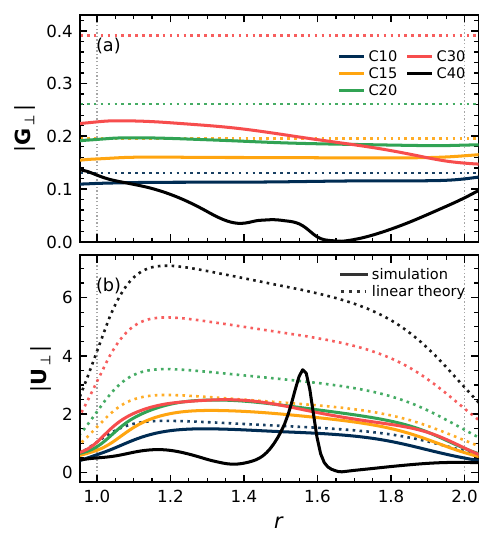}
    \end{minipage}
    \hfill
    \begin{minipage}[c]{0.52\textwidth}
        \centering
        \includegraphics[width=\linewidth]{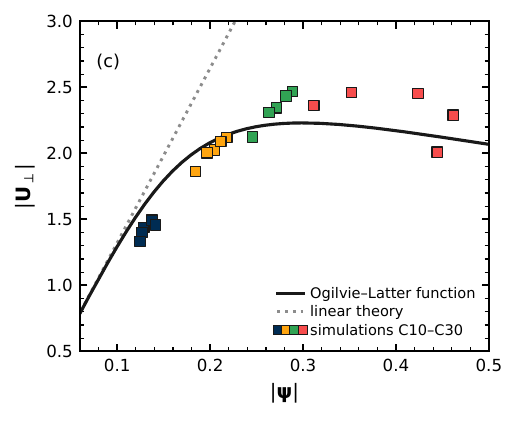}
    \end{minipage}

    \caption{
    Nonlinear torque measured in simulations C10--C30 at $t=125.6$,
    and in C40 at $t=188.40$ (after the broken disk has settled).
    \textbf{(a)} and \textbf{(b):}
    Radial profiles of the in-plane torque $|\vec{G}_{\perp}|$ and the corresponding $|\vec{U}_{\perp}|=|\vec{G}_{\perp}|/\sigma$, respectively.
    Solid curves show the simulations, and dotted curves show the
    linear theory predictions.
    \textbf{(c):} 
    Relation between $|\vec{U}_{\perp}|$ and $|\vec{\psi}|$.
    Squares show measurements from simulations C10 to C30 at $t=125.6$ and $r=1.2$, $1.3$, $\ldots$, $1.6$.
    The solid black curve is the nonlinear prediction from the shearing-box model of~\citet{Ogilvie.2013.MNRAS} for $\alpha=0.019$ and $\epsilon=0$; the dotted gray line is the linear prediction from Equation~\eqref{eq:Uinv}.
    }
    \label{fig:nonlinear-torque}
\end{figure*}

\begin{figure}[t]
    \epsscale{1.1}
    \plotone{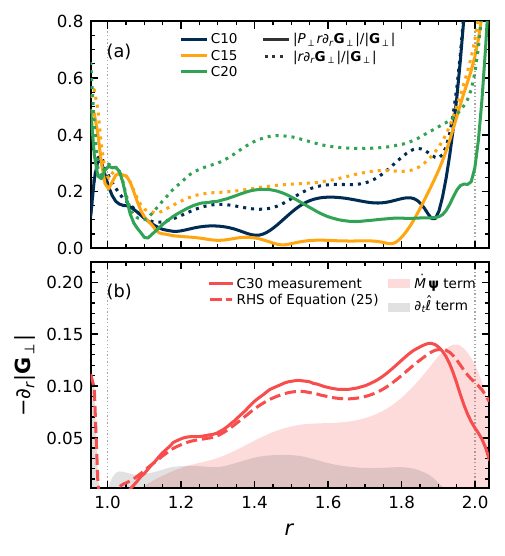}
    \caption{
    \textbf{(a)}
    Near-constancy of the orientation of $\vec{G}_\perp$. 
    The solid curves show $|P_\perp r\partial_r\vec{G}_\perp|/|\vec{G}_{\perp}|$, which vanishes in the nonlinear theory (see Equation~\eqref{eq:dGdr-vec} and surrounding discussion).
    The fact that it is much less than unity shows that 
    the nonlinear theory prediction ($P_\perp r\partial_r\vec{G}_\perp=0$) approximately holds.
    For comparison, the dotted curves drop the $P_\perp$ projection, which quantifies the larger error that would be made if one ignored the perpendicularity constraint.
    \textbf{(b)} 
    Explanation for why $|\vec{G}_\perp|$ is not constant in run C30.
    The solid curve shows the simulated $\partial_r|\vec{G}_\perp|$, and the dashed curve shows the prediction based on the nearly exact equation (Equation~\eqref{eq:dGWdr-exact2}). 
    The dashed curve is further broken down into its two contributing terms (see the right-hand side of Equation~\eqref{eq:dGWdr-exact2}).
    Those two terms are negligible for runs C10 to C20, but not for C30.
    }
    \label{fig:nonlinear-dGdr}
\end{figure}

\subsection{Detailed Comparison with the Nonlinear Theory}
\label{sec:nonlinear-torque}

We compare the simulation results with the nonlinear theory presented in Section~\ref{sec:nonlinear-theory}, following the logical progression of the graphical solution in Figure~\ref{fig:unification}(a)-(e). 
The first element of the theory is that $|\vec{G}_\perp|$ is spatially uniform. 
Figure~\ref{fig:nonlinear-torque}(a) shows profiles of $|\vec{G}_\perp|$ in the simulations, where $\vec{G}_\perp$ is measured via Equation~\eqref{eq:G_perp_novis}.
For runs C10 to C20, $|\vec{G}_\perp|$ is indeed nearly constant. 
But in C30 it is not, for reasons to be explained shortly.
The dotted lines in this panel are the linear theory predictions.
The linear theory is adequate for C10, but it increasingly overpredicts the torque at larger $\beta_{\rm out}$. 
In the broken disk (C40), the torque is also not constant, and vanishes close to where the break occurs. 

Figure~\ref{fig:nonlinear-torque}(b) shows the profiles of $|\vec{U}_{\perp}|\equiv |\vec{G}_\perp|/\sigma$, as in Figure \ref{fig:unification}(b). 
As $\beta_{\rm out}$ is raised towards its largest values, $|\vec{U}_{\perp}|$ saturates at a value of $\approx 2.3$, for the disks that do not break. 
That is similar to the peak in Figure~\ref{fig:unification}(c), in sharp contrast to the prediction of linear theory (dotted curves), for which $|\vec{U}_{\perp}|$ reaches much larger values. 
For the broken disk, the largest $|\vec{U}_{\perp}|$ is not much higher than 2.3, which suggests that the peak of $|\vec{U}_\perp|$ remains useful for characterizing the disk's break. 

In the next step of the nonlinear theory, $|\vec{U}_{\perp}|$ predicts $|\vec{\psi}|$ via the Ogilvie-Latter function.
Figure~\ref{fig:nonlinear-torque}(c) shows $|\vec{U}_{\perp}|$-vs-$|\vec{\psi}|$ within each of the non-breaking simulations at the fiducial time, evaluated at five values of $r$ within the gap. 
The solid curve is the same Ogilvie--Latter function shown previously in Figure~\ref{fig:unification}(c).
As in that figure, we set $\epsilon=0$ in the Ogilvie--Latter function, which is why we restrict to $r$ within the gap.
The simulation results roughly agree with the Ogilvie-Latter prediction, in that their $|\vec{U}_{\perp}|$ hits a maximum at $|\vec{\psi}|\approx 0.3$. 
However, at $|\vec{\psi}|\gtrsim 0.3$, the simulated $|\vec{U}_{\perp}|$ is slightly higher than predicted, and does not show a clear decline. 
Furthermore, from the argument presented in Section~\ref{sec:nonlinear-theory}, the disk would be expected to break if $|\vec{\psi}|\gtrsim 0.3$ somewhere in the disk; but the C30 simulation does not break even though it reaches $|\vec{\psi}|\sim 0.45$.
This discrepancy may be because the peak in the true $|\vec{U}_\perp|$-$|\vec{\psi}|$ relationship is at a slightly larger value of $|\vec{\psi}|$. 
Nonetheless, simulation C30 is close to the threshold for breaking, as evidenced by the fact that C40 breaks. 
This strongly suggests that the peak in $|\vec{U}_{\perp}|$ is the key driver of breaking.

Figure~\ref{fig:nonlinear-torque} thus confirms the most important elements of the nonlinear theory. 
We conclude this subsection with two further confirmations. 
First, Figure~\ref{fig:nonlinear-dGdr}(a) verifies that not only is the magnitude $|\vec{G}_\perp|$ nearly constant, but so is its orientation, as predicted by Equation~\eqref{eq:dGdr-vec}. 
See the caption for further details.  
Second, Figure~\ref{fig:nonlinear-dGdr}(b) accounts for the non-constancy of $|\vec{G}_\perp|$ in run C30, as seen in Figure \ref{fig:nonlinear-torque}(a).  
In particular, in Appendix~\ref{app:nonlinear}, we derive the leading corrections to Equation~\eqref{eq:dGdr-norm}:
\begin{align}
\label{eq:dGWdr-exact2}
    \partial_r|\vec{G}_\perp| \simeq \frac{h}{r}\dot{M}\vec{|\psi|} + \mathcal{M}h\left(\vhat{\psi} \cdot \partial_t\vhat{l} \right) \ ,
\end{align}
where $\mathcal{M}$ is the mass per unit radius (Equation~\eqref{eq:app-M-def}) and $h\equiv|\vec{L}|/\mathcal{M}$ is the specific angular momentum.
The first term on the right-hand side is driven by the fact that accreting mass in a warped disk must reorient its angular momentum vector as it drifts inwards, to remain aligned with the disk.
The second term accounts for the temporal evolution of $\vhat{l}$, which can be non-negligible when the surface density changes quickly enough.
Figure~\ref{fig:nonlinear-dGdr}(b) shows that both terms on the right-hand side account for the departure from constancy of $|\vec{G}_\perp|$ in run C30.

\begin{figure}[t!]
    \epsscale{1.10}
    \plotone{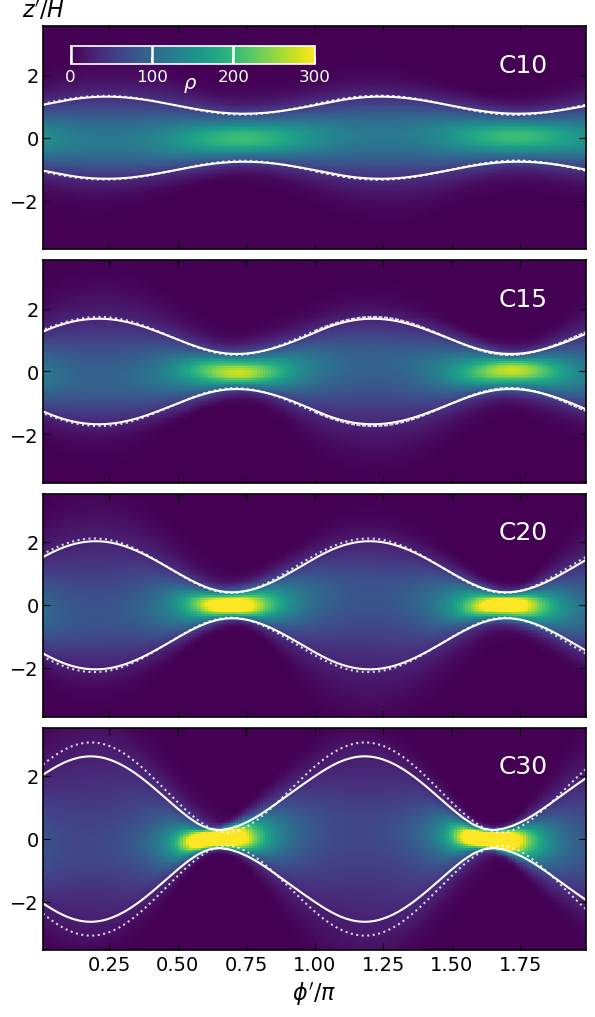}
    \caption{
    Vertical bouncing in nonlinear warped disks.
    The panels show the density in a cross-section
    at $r=1.5$ for simulations C10--C30, after rotating to the local disk frame. 
    Bouncing is modest in C10 and becomes extreme in C30, which lies just below the threshold for breaking.
    Solid white curves show the local scale height measured from the simulations as the density-weighted root-mean-square distance from the midplane:
    $H=\left[\int r^2(\theta'-\pi/2)^2 \rho\,d\theta' / \int \rho\,d\theta'\right]^{1/2}$.
    Dotted curves show the prediction from~\citet{Ogilvie.2013.MNRAS}, obtained by solving their Equations (74)-(78) with $\alpha=0.019$, $\epsilon=0$, and using the simulated local $\vec{\psi}$.
    The predicted and measured scale heights agree very well.}
    \label{fig:simulation-mid-bouncing}
\end{figure}

\subsection{Bouncing and the Peak in $|\vec{U}_{\perp}|$}
\label{sec:nonlinear-bouncing}

Given the importance of the maximum $|\vec{U}_{\perp}|$ in Figure~\ref{fig:nonlinear-torque}(c) for breaking disks, we here examine its cause.  
We find that the maximum closely coincides with the onset of extreme ``bouncing'' of the scale height.
Figure~\ref{fig:simulation-mid-bouncing} shows cross sections of the density field at $r=1.5$, in the local disk frame (as shown previously for run C03 in Figure~\ref{fig:simulation-linear-primitive-field}). 
In all runs, the scale height oscillates twice per orbit. 
For run C30, which is just below the threshold for breaking, the amplitude of oscillations is extreme: the scale height bounces from 0.01 to 0.1. 
The solid white curves in the figure show the measured scale height, and the dotted white curves are the prediction from~\citet{Ogilvie.2013.MNRAS}, showing very good agreement (see caption for details). 
Physically, the origin of the extreme bouncing is a nonlinear resonance with sloshing~\citep{Fairbairn.2021.MNRAS.b,Kaaz.2025.ApJ}.
This resonance differs from the one that drives the large sloshing response from the warp. 
The reason that extreme bouncing limits $|\vec{U}_{\perp}|$ is primarily because it detunes the original (warp-sloshing) resonance. 

\begin{figure}[t!]
    \epsscale{1.15}
    \plotone{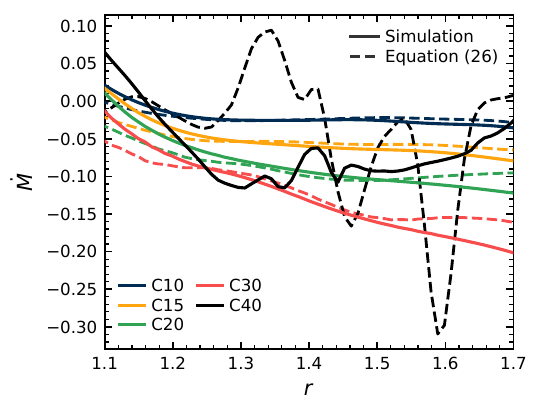}
    \caption{
    Mass accretion rate $\dot{M}$ at $t=125.6$ in simulations C10 to C30 and at $t=188.4$ in C40.
    Solid curves are measurements of $\dot{M}$ with Equation~\eqref{eq:app-Mdot-def}, while dashed curves show the right-hand side of Equation~\eqref{eq:sim-Mdot-G} using the measured internal torque.
    We omit the viscous contribution in $G_\parallel^{\rm in}$ because it is subdominant.
    }
    \label{fig:simulation-mid-Mdot}
\end{figure}

\subsection{Warp-Induced Accretion}
\label{sec:accretion}

Moderate warps can drive rapid accretion~\citep{Ogilvie.1999.MNRAS}. 
Figure~\ref{fig:simulation-mid-Mdot} shows the accretion rate ($\dot{M}$) in the simulations (solid curves).
In Appendix~\ref{app:nonlinear}, we show that conservation of mass and angular momentum implies that the accretion rate is
\begin{align}
\label{eq:sim-Mdot-G}
    \dot{M}&\approx {1\over r\partial_r (\Omega r^2)}\left[\vec{\psi}\cdot\vec{G}_\perp - r\partial_r G_\parallel^{\rm in}  \right] \ ,
\end{align}
(Equation~\eqref{eq:mdotapp}), where  $G_\parallel^{\textrm{in}}$ is the parallel internal torque (Equation~\eqref{eq:gpar}).
This expression is also derived in~\citet[][Equation~51]{Ogilvie.1999.MNRAS}.  
The dashed curves in the figure show the right-hand side of Equation~\eqref{eq:sim-Mdot-G}, which is seen to agree adequately with the non-breaking simulations. 

Warp-induced accretion can be very rapid, which we show by estimating the terms in Equation~\eqref{eq:sim-Mdot-G}. 
In an unwarped disk, $G_\parallel^{\rm in}$ is purely viscous, with magnitude $G_\parallel^{\rm in}\sim \sigma\alpha$, leading to the familiar result $\dot{M}\sim -\sigma \alpha/(r^2\Omega)\sim -\Sigma H^2 \Omega \alpha$. 
In a warped disk, the first bracketed term in Equation~\eqref{eq:sim-Mdot-G} contributes $\vec{\psi}\cdot\vec{G}_\perp=-\sigma \vec{\psi}\cdot \vec{U}_\perp\sim -\sigma \psi^2/\alpha$ (from linear theory, Equation~\eqref{eq:eom1v}, assuming $|\epsilon|\ll \alpha$).  
The warp also contributes to $G_\parallel^{\rm in}$, with $G_\parallel^{\rm in}/(\vec{\psi}\cdot\vec{G}_\perp)\simeq 1/4$~(see Equations~(95) and~(96) in~\citet{Ogilvie.2013.MNRAS} for their $Q_1$ and $Q_4$ terms). 
We therefore obtain
\begin{align}
\label{eq:Mdot-estimate}
    \dot{M}&\sim -{\sigma\over r^2\Omega} {|\vec{\psi}|^2\over\alpha} \ ,  \ \ \textrm{for} \ |\vec{\psi}|\gtrsim\alpha
\end{align}
which exceeds the unwarped accretion rate by a factor of $(|\vec{\psi}|/\alpha)^2$, and matches onto it for extremely small warps ($|\vec{\psi}|\sim\alpha$).
Near the threshold for strongly nonlinear behavior and disk breaking ($|\vec{\psi}|\sim\sqrt{\alpha}$; see Section~\ref{sec:viscosity}), the accretion rate is extremely large: it is the same as that of an $\alpha=1$ disk. 

We also plot the result from C40 at $t=188.4$.
Even though the disk has become two misaligned plates, $\dot{M}$ flows through the break at $r\approx 1.6$ without difficulty. 

\section{Unbreaking}
\label{sec:breaking-steady-state}

Simulation C40 shows that a sufficiently large imposed misalignment drives the disk into a broken configuration. 
Is this outcome merely a consequence of the initial condition and transient evolution, or does it reflect the true absence of a continuous warp steady state, as predicted in Section~\ref{sec:nonlinear-theory}?
To address this question, we initialize the disk in a broken configuration and examine whether that changes the result.

The initial surface density profile is the same as before, but the initial inclination is imposed as a step function,
\begin{align}
    \beta(r) =
    \begin{cases}
    0 & \text{ if } r<1.5, \\
    \beta_{\rm out} & \text{ if } r>1.5.
    \end{cases}
\end{align}
No initial sloshing motion is added.
We consider three values of the imposed outer inclination, $\beta_{\rm out}=0.2$, $0.3$, and $0.4$. 
These runs will be referred to as C20-unbreak, C30-unbreak, and C40-unbreak.

\begin{figure*}[t!]
    \centering
    \epsscale{1.1}
    \plotone{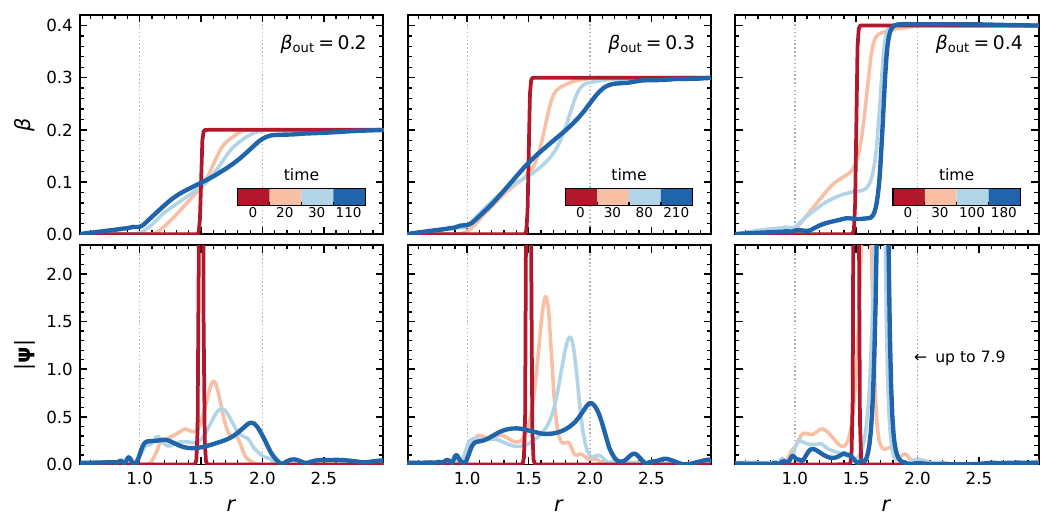}
    \caption{
    Evolution from an initially broken state (``unbreaking''):
    In each column, the dark red curves are the initial $\beta$ and $|\vec{\psi}|$ profiles, and the dark blue colors show the final configuration. 
    By the time of their last snapshots, all disks have reached quasi-steady states.
    The C20-unbreak and C30-unbreak disks unbreak and relax toward continuous warped profiles, whereas the $\beta_{\rm out}=0.4$ disk remains broken.
    }
    \label{fig:simulation-unbreak-beta-psi}
\end{figure*}

Figure~\ref{fig:simulation-unbreak-beta-psi} shows the evolution in these simulations, clearly indicating a bifurcation in the outcomes.
In the C20-unbreak and C30-unbreak runs, the inner and outer disk portions reconnect and the inclination profile becomes smooth. 
By the end of the simulations, the $\beta$ and $|\vec{\psi}|$ profiles are the same as the steady states found in Section~\ref{sec:nonlinsim}.
In contrast, the C40-unbreak disk remains broken.
Despite some modest evolution, the $\beta$ profile stays close to a step function, and the warp $|\vec{\psi}|$ remains highly localized. 

These simulations show that whether the disk ends up continuous or broken is independent of the initial condition.
Instead, it is controlled by the existence of a stable steady-state solution. 

\begin{figure}[t!]
    \centering
    \epsscale{1.2}
    \plotone{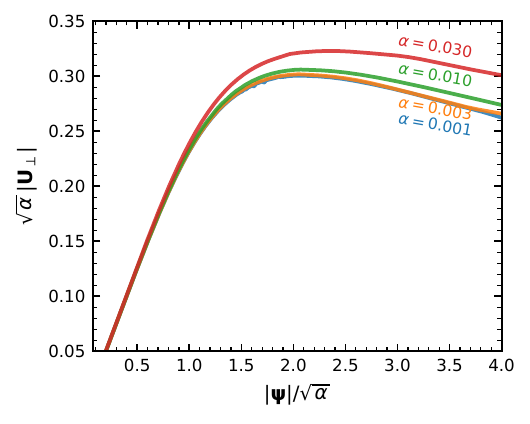}
    \caption{
    Viscosity dependence of the nonlinear $|\vec{U}_{\perp}|$--$|\vec{\psi}|$ relation from the local shearing-box model of \citet{Ogilvie.2013.MNRAS}, with $\epsilon=0$.
    The relations are plotted in the rescaled variables $|\vec{\psi}|/\sqrt{\alpha}$ and $\sqrt{\alpha}|\vec{U}_{\perp}|$ to illustrate their universal form in the limit $\alpha\rightarrow 0$.
    }
    \label{fig:alpha-scaling}
\end{figure}

\section{Effect of Viscosity}
\label{sec:viscosity}

As previously emphasized, the Ogilvie-Latter function  $\vec{U}_\perp(\vec{\psi})$ controls nonlinear behavior, including breaking and bouncing. 
Until now, we have considered only the case $\alpha=0.019$. 
Figure~\ref{fig:alpha-scaling} shows the relation between $|\vec{U}_\perp|$ and $|\vec{\psi}|$ predicted by the Ogilvie--Latter theory for different values of $\alpha$, with $\epsilon=0$. 
For $\alpha\lesssim 0.03$, the Ogilvie-Latter function approaches a universal form when expressed in scaled coordinates. 
The peak of the function occurs at 
\begin{align}
    \psi_{\rm crit}\simeq2\sqrt{\alpha}.
    \label{eq:alpha-psi-crit}
\end{align}
Thus disks should break when $|\vec{\psi}|\gtrsim 2\sqrt{\alpha}$. 
In a forthcoming paper, we address the reason for the universal form seen in Figure~\ref{fig:alpha-scaling}.

\begin{figure*}[t!]
    \centering
    \epsscale{1.1}
    \plotone{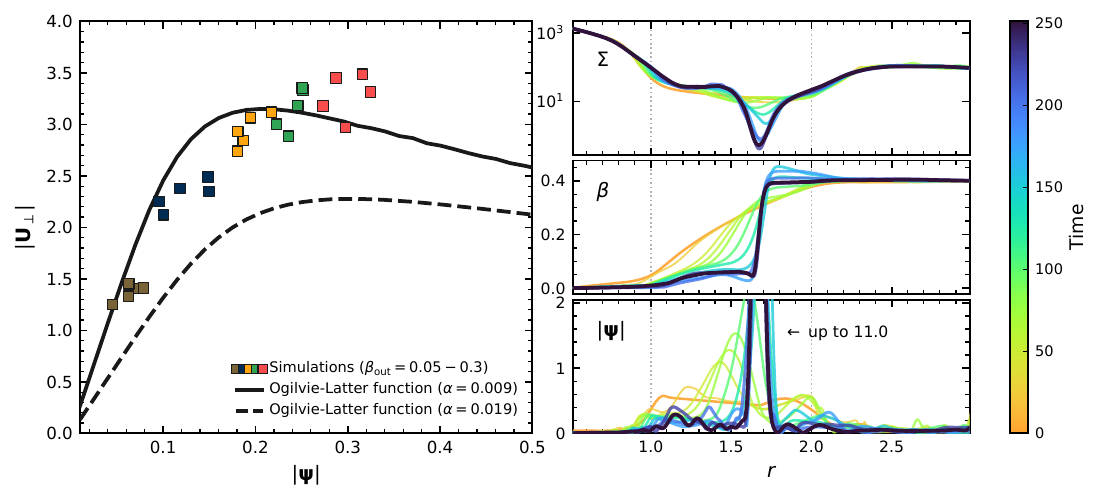}

    \caption{
    Simulation results with low viscosity ($\alpha=0.009$).
    \textbf{Left:} Comparison with the Ogilvie-Latter function, as in Figure~\ref{fig:nonlinear-torque}. 
    The dashed curve shows the prediction for the higher viscosity, $\alpha=0.019$, which clearly disagrees with the simulation results.
    \textbf{Right:} Time evolution of the breaking run, with $\beta_{\rm out}=0.4$. 
    }
    \label{fig:alpha001-Upsi}
\end{figure*}

We check the viscosity dependence with a set of simulations that are equivalent to the ones presented earlier, but with viscosity decreased to $\alpha=0.009$.
The initial disk structure, boundary conditions, and other simulation parameters are unchanged. 
We evolve these runs for twice as long as the fiducial simulations to accommodate the longer damping time at lower viscosity.
We find that the disk breaks for $\beta_{\rm out}=0.4$, and does not for $\beta_{\rm out}\leq 0.3$. 
This is in mild tension with the $\sqrt{\alpha}$ scaling predicted in Equation~\eqref{eq:alpha-psi-crit}. 

For a more detailed comparison, the left panel of Figure~\ref{fig:alpha001-Upsi} compares the Ogilvie-Latter function with the result from the low-$\alpha$ simulations that do not break. 
The agreement remains good.  
Thus the theory explains the structure of unbroken disks  well, even though the precise breaking value of $|\vec{\psi}|$ is off by around 50\%. 
The right panels of Figure~\ref{fig:alpha001-Upsi} show the time evolution of the broken run. 
This run is deeper in the wave-like regime ($\alpha/h=$ 0.35 at the radius of the break) and it breaks in a similar way to the higher $\alpha$ case (Figure~\ref{fig:nonlinear-simulation-summary2}), which lies near the boundary between wave-like and diffusive regimes ($\alpha/h=0.75$).

\begin{figure*}[t]
    \hspace*{-0.12\columnwidth}
    \epsscale{1.2}
    \plotone{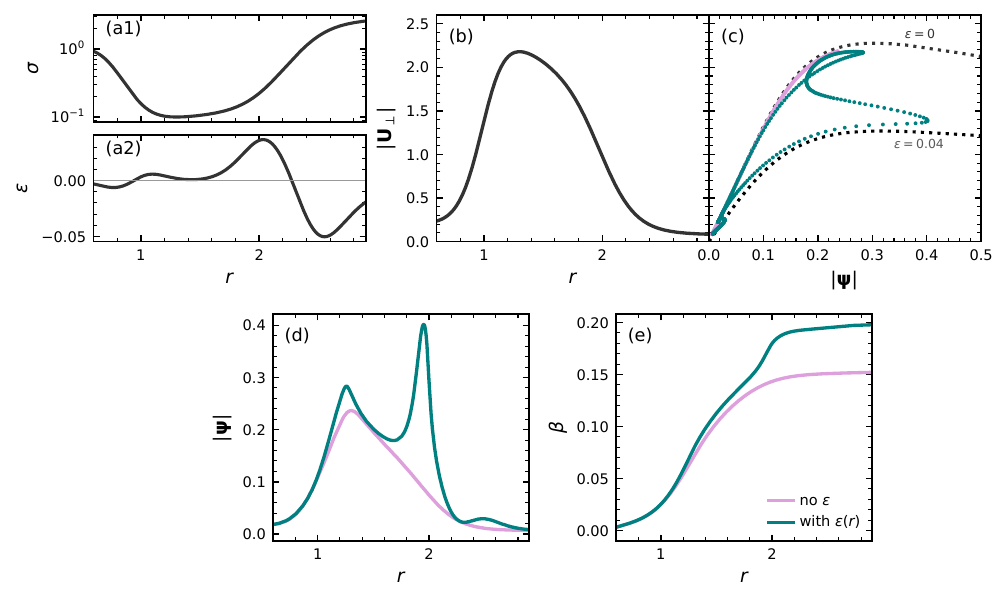}
    \caption{
    Same as Figure~\ref{fig:unification}, but illustrating the effects of nonzero $\epsilon$.
    The black curves show the background $\sigma$ and $\epsilon$ profiles, as well as the radial profile of $|\vec{U}_\perp|$ adopted to construct the solutions in (c) to (e).
    The colored curves and dots correspond to solutions obtained with $\epsilon=0$ and the radially varying $\epsilon(r)$ shown in panel (a2).
}
    \label{fig:GUT-epsilon}
\end{figure*}

\section{Theory With $\epsilon \neq 0$}
\label{sec:epsilon}

In the nonlinear theory presented in Figure~\ref{fig:unification}, we set $\epsilon = 0$ for simplicity. 
That was adequate for explaining the inclination profile in the central part of the disk (i.e., in the gap), because $|\epsilon|<\alpha$ there (Figure~\ref{fig:simple-solutions}(b)). 
But $|\epsilon|>\alpha$ near the edges of the gap, and thus our global prediction for the inclination profile was inadequate.  

We rectify that by repeating the analysis in Figure~\ref{fig:unification} here, but including the nonzero $\epsilon$ in the Ogilvie--Latter function $\vec{U}_\perp(\vec{\psi})$.\footnote{
We continue to assume that $|\vec{G}_\perp|$ is constant, rather than integrate Equation~\eqref{eq:dGdr-vec}, because we estimate that the full integration will have a modest effect. 
}
The result is shown in Figure~\ref{fig:GUT-epsilon}.
Panel (a2) shows the $\epsilon$ profile. 
Panel (b) shows the $|\vec{U}_\perp|$ that comes from the largest allowable $|\vec{G}_\perp|$ in this disk, above which the Ogilvie-Latter function becomes multi-valued. 
Panel (c) shows the predicted $|\vec{\psi}|$, based on the modified Ogilvie-Latter function (teal for $\epsilon\ne 0$). 
We also show in pink what happens at $\epsilon=0$, with the same $|\vec{G}_\perp|$ as for the teal curve. 
A larger $|\epsilon|$ makes the disk ``softer,'' i.e., easier to bend, and thus $|\vec{\psi}|$ reaches larger values.
The resulting warp and inclination profiles are shown in panels (d) and (e). 
Since the teal curve is the last unbroken profile, it shows that this disk should break at $\beta_{\rm out}=0.2$, rather than 0.15 as predicted in Figure~\ref{fig:unification}, because of the softened disk. 
By contrast, our simulated disk breaks at a $\beta_{\rm out}$ between $0.3$ and $0.4$. 
Thus including $\epsilon$ leads to better agreement with the simulation, although a discrepancy remains.  
The warp profile (panel d) also shows better qualitative agreement with the simulated ones (Figure~\ref{fig:nonlinear-simulation-summary1}(d)). 
In particular, the peak in the simulated $|\vec{\psi}|$ near the outer edge of the gap is now seen to be due to the $\epsilon$-induced softening there.

\section{Discussion}
\label{sec:discussion}

\subsection{Disk Breaking}
We have shown that the criterion for disk breaking is that $|\vec{U}_\perp|$ reaches a maximum with respect to $|\vec{\psi}|$, as determined by the Ogilvie-Latter function. 
The reason is simply that the maximum limits the in-plane torque magnitude $|\vec{G}_\perp|=\sigma|\vec{U}_\perp|$ that the disk can sustain.
\citet{Dogan.2018.MNRAS} derive the same criterion, but in a different way.
They perform a time-dependent linear stability analysis on a warped disk in the diffusive regime, and show that instability ensues when the $|\vec{U_\perp}|-|\vec{\psi}|$ relation is at a maximum.
The two arguments are essentially equivalent.
Because our torque argument is time-independent, it shows 
that the criterion of \citet{Dogan.2018.MNRAS} applies in both regimes---wave-like and diffusive.

\citet{Tremaine.2014.MNRAS} study disks that are warped by a misaligned quadrupolar potential or black hole spin.
They solve the one-dimensional time-dependent warp equations in the diffusive regime, while including the full Ogilvie-Latter function, as well as the warp-modified $\dot{M}$ (Equation~\eqref{eq:sim-Mdot-G}).
They find that for misalignments larger than a critical value, the equations admit no steady-state solution.
That is closely related to disk breaking, as evidenced by the fact that their warp becomes very large as the critical misalignment is approached. 
But in their case it is a dip in $\Sigma$ that drives the large warp. 
We see a similar effect in our breaking simulations, whereby the surface density dips to small values at the location of the break, which ``softens'' the disk there, producing a stronger warp (Figure~\ref{fig:nonlinear-simulation-summary2}). 
That dip in $\Sigma$ may be understood qualitatively by the warp-dependence of $\dot{M}$ in Equation~\eqref{eq:sim-Mdot-G}. 
The two phenomena---the dip in $\Sigma$ and the peak in $|\vec{U}_\perp|$---are likely closely related, although we leave the details of the interplay to future work.
More importantly, the results of this paper suggest a solution for what happens above the critical misalignment of~\citet{Tremaine.2014.MNRAS}: the disk becomes a steady broken disk. 
Such a disk would have a dip in $\Sigma$ at the break, as in Figure~\ref{fig:nonlinear-simulation-summary2}, while the accretional $\dot{M}$ proceeds unhindered across the break, as in Figure~\ref{fig:simulation-mid-Mdot}.

An alternative view of disk breaking is that it occurs when externally driven precession is faster than the warp travel time (e.g., \citealt{Nixon.2013.MNRAS,Zhu.2019.MNRAS,Rabago.2024.MNRAS}). 
In this view, disk breaking is determined purely by the linear warp equations.
Although this view is supported by hydrodynamical simulations, we suggest that it represents only a transient phase.  
If a disk is initially misaligned relative to a strong external quadrupole, it may break and then heal. 
But after a timescale longer than the warp propagation and damping times, the disk should settle into its warp steady state---the generalization of the Laplace plane.  
Whether or not that settled disk breaks should be determined by the nonlinear dynamics considered here and in~\citet{Tremaine.2014.MNRAS} and~\citet{Dogan.2018.MNRAS}.

\citet{Held.2026.MNRAS, Held.2026.arXiv} study time-dependent warp dynamics in simulations with and without differential precession. 
Their disk breaks for sufficiently large initial tilt and precession rates.
They also connect disk breaking to the transition from linear to nonlinear behavior.
But they do not pin down a sharp transition between disks that break and do not, which is more difficult to do in their transient setup than with a steady-state approach.

\subsection{Parametric Instability}
Since radial and azimuthal sloshing motions vary with height and can also vary in time, the resulting shear flow can be parametrically unstable~\citep{Papaloizou.1995.MNRAS,Gammie.2000.MNRAS}.
We have not seen evidence for this instability in our simulations, which should appear as structure in the $r$-$\theta$ plane on a length scale $\lesssim H$. 
\citet{Paardekooper.2019.MNRAS} perform simulations with $\alpha=0.01$, and show that the parametric instability disappears at $|\vec{\psi}|\gtrsim 0.07$ (their Figure 8).
The absence of the instability in our simulations is presumably of the same origin. 

Our spatial resolution should be adequate to resolve the parametric instability, if it operates. 
The radial and vertical distance between our grid points is $\Delta r \approx 0.27H$ and $r\Delta \theta\approx 0.08H$, in the center of the disk.
In comparison,~\citet{Ogilvie.2013.MNRAS.b} show that the radial wavelength of the first parametric resonance is $3.3H$ and the vertical length scale is $\sim H$ (even though their derivation assumes $|\vec{\psi}|\ll \alpha$, which is violated throughout most of our simulations).
As an extra check, we have repeated simulation C30 with increased resolution, in one case doubling both $N_r$ and $N_{\phi}$, and in a second doubling $N_{\theta}$. 
But the higher-resolution simulations show little difference with C30, and, as with C30, they exhibit little structure in the $r$-$\theta$ plane.

\section{Conclusions}
We studied accretion disks with variable inclination. 
Since warps travel quickly, it is appropriate to study the steady-state inclination profile. 
We thus adopted a setup in which the disk's innermost and outermost inclinations are held fixed, and found the steady profile in between.
Our principal findings are as follows:
\begin{itemize}
    \item For small (linear) warps, disks bend mostly where $\Sigma H^2$ is smallest.
    The predictions of linear theory~\citep[e.g.,][]{Papaloizou.1995.ApJ,Lubow.2000.ApJ} agree with the results of 3D hydrodynamical simulations. 
    
    \item We developed a nonlinear theory based on the constancy of $\vec{G}$ and on the Ogilvie-Latter function $\vec{U}_\perp(\vec{\psi})$, where $\vec{U}_\perp\equiv -\vec{G}_\perp/\sigma$. 
    The theory is depicted graphically in Figure~\ref{fig:unification}.  

    \item Disks break when $|\vec{\psi}|>\psi_{\rm crit}\approx 2\sqrt{\alpha}$ (Equation~\eqref{eq:alpha-psi-crit}).
    As $|\vec{\psi}|$ approaches $\psi_{\textrm{crit}}$ from below, nonlinear effects become increasingly important.  
    Nonlinearity has a modest impact on the inclination and warp profiles (Figure~\ref{fig:nonlinear-simulation-summary1}(b) and (d)). 
    But it has a large impact on the torque (Figure~\ref{fig:nonlinear-torque}). 
    In particular, the dramatic vertical bouncing of the scale height---by a factor of 10 or more near $\psi_\textrm{crit}$ (Figure~\ref{fig:simulation-mid-bouncing})---limits the allowed torque (or really $|\vec{U}_\perp|$).
    \footnote{Since the sloshing amplitude is $v_r\sim c_s|\vec{\psi}|/\alpha$ within a scale height of the midplane in the linear regime, nonlinearity and breaking occur when $v_r\sim c_s/\sqrt{\alpha}$, which is extremely supersonic. 
    This contradicts some previous estimates that horizontal motions would be limited to roughly the sound speed due to shocks~\citep[e.g.,][]{Terquem.1999.ASPC, Nelson.2000.MNRAS,Sorathia.2013.ApJ}
    }

    \item Overall, the nonlinear theory compares well with the results of hydrodynamical simulations, including its predictions for the torque (Figures~\ref{fig:nonlinear-torque} and~\ref{fig:alpha001-Upsi}), bouncing amplitude (Figure~\ref{fig:simulation-mid-bouncing}), and accretion rate (Figure~\ref{fig:simulation-mid-Mdot}).  
    But the breaking $|\vec{\psi}|$ is underpredicted by around 50\%, for a reason that we were unable to identify.
    Near the breaking threshold, the accretion rate is enormous, and is the same as for an $\alpha=1$ disk, independent of the true $\alpha$. 

    \item We argue that disk breaking is generically due to the nonlinear effect presented here, which is the same as that of  \citet{Dogan.2018.MNRAS}.  
    
 \end{itemize}

\begin{acknowledgments}
We thank Gordon Ogilvie, Diego Munoz, Rixin Li, Nicholas Kaaz, Alexander Dittmann, Jeremy Rath, and Jupiter Ding for their stimulating discussions.
Jiaru Li is supported by a CIERA Postdoctoral Fellowship.
YL acknowledges NASA grants 80NSSC23K1262\slash80NSSC26K1417 and 
80NSSC26K1383.
This work used computing resources provided by Northwestern University and the Center for Interdisciplinary Exploration and Research in Astrophysics (CIERA). 
This research was supported in part through the computational resources and staff contributions provided for the Quest high-performance computing facility at Northwestern University which is jointly supported by the Office of the Provost, the Office for Research, and Northwestern University Information Technology.
\end{acknowledgments}

\software{{\tt Athena++} \citep{Stone.2020.ApJS}, {\tt Matplotlib} \citep{Hunter2007_matplotlib}, {\tt NumPy} \citep{Harris+2020_NumPy}, {\tt SciPy} \citep{Virtanen2020_scipy}}


\appendix

\section{Derivation of the Linear Warp Equations}
\label{app:derivations}

We derive the linearized equations of motion for a warp in a globally isothermal protoplanetary disk.
The disk is governed by the momentum and continuity equations,
\begin{align}
\label{eq:Fluid_momm_full}
    \left(\partial_t + \vec{v}_{\rm tot}\cdot\grad\right)\vec{v}_{\rm tot} 
    &= -\grad\Phi -c_s^2\grad\lambda_{\rm tot},\\
\label{eq:Fluid_cont_full}
    \left(\partial_t + \vec{v}_{\rm tot} \cdot\grad\right)\lambda_{\rm tot}
    &= -\grad\cdot\vec{v}_{\rm tot},
\end{align}
where the subscript ``tot'' denotes the total value (background + perturbation), $\vec{v}_{\rm tot}$ is the velocity vector, 
\be
\lambda_{\rm tot}=\ln{\rho_{\rm tot}}
\ee
is the logarithm of the density, $c_s$ is the globally constant sound speed, and $\Phi$ is the gravitational potential of the central star.
We temporarily ignore viscosity.

We shall decompose 
\be
\label{eq-app:total-expand}
    \lambda_{\rm tot} &=& \lambda + \lambda', \\
    \vec{v}_{\rm tot} &=& \vec{v} + \vec{v}',
\ee
where unsubscripted $\lambda$ and $\vec{v}$ denote the background, and primed quantities denote the perturbation. 

\subsection{Background}
\label{app:derivations-background}

The background is taken to be axisymmetric and aligned with the vertical axis.
In cylindrical coordinates $(R, \phi, z)$, $\vec{v} = (v_R, v_\phi, v_z) = (0, R\Omega, 0)$.  
The angular frequency $\Omega(R,z)$ and $\lambda(R,z)$ are related by
\begin{align}
\label{eq:Omega_vs_lambda_1}
    R\Omega^2 & = c_s^2 \partial_R \lambda + \partial_R \Phi, \\
\label{eq:Omega_vs_lambda_2}
    0 & = c_s^2 \partial_z \lambda + \partial_z \Phi
\end{align}
based on Equation~\eqref{eq:Fluid_momm_full}.

Taking $\partial_z$\eqref{eq:Omega_vs_lambda_1} - $\partial_R$\eqref{eq:Omega_vs_lambda_2} gives $\partial_z\Omega = 0$.
Hence, $\Omega$ can be determined by evaluating Equation~\eqref{eq:Omega_vs_lambda_1} at the midplane, which yields
\be
\Omega^2 = \Omega_{\rm K}^2 + {c_s^2\over R}\partial_R \lambda_{\rm mid}
\label{eq:om1}
\ee
where $\Omega_{\rm K}=\Omega_{\rm K}(R)$ is the Keplerian frequency  and 
$\lambda_{\rm mid}=\lambda\vert_{z=0}$.
Taking $z\times$\eqref{eq:Omega_vs_lambda_1} - $R\times$\eqref{eq:Omega_vs_lambda_2} leads to
\begin{align}
\label{eq:dlambdadz_bg}
    \partial_z \lambda = -\frac{z}{H^2} + \frac{z}{R}\partial_R\lambda,
\end{align}
where 
\be
H=c_s/\Omega \ .
\ee
Near the midplane of the disk, the first term on the right-hand side is dominant over the second as $H^2 \ll R^2$, so $\rho \propto \exp\left\{-z^2/(2H^2)\right\}$.
Therefore, the background volume density of the disk has the form
\begin{align}
\label{eq:rho_bg}
    \rho(R,z) = \frac{\Sigma}{\sqrt{2\pi}H} \exp{\left\{-\frac{z^2}{2H^2}\right\}},
\end{align}
where $\Sigma(R)$ is the radial profile of the disk surface density, which can be chosen freely.

In terms of $\Sigma$, Equation~\eqref{eq:om1} becomes
\be
\label{eq-app:Omega_bg}
\Omega^2 = \Omega_{\rm K}^2 + {c_s^2\over R}\partial_R\ln{\left(\Sigma\over H\right)}.
\ee
For the linear perturbations, we shall  need the epicyclic frequency, 
\be
\kappa^2\equiv R^{-3}\partial_R(R^4\Omega^2)
\label{eq:kappadef}
\ee
and its deviation from $\Omega$ via
\be
\epsilon  &\equiv& {\kappa^2\over \Omega^2}-1
\label{eq:epsilon}
\\
\label{eq:epsilon-2}
 &=& {R\partial_R \ln(\Omega^2R^3)}
 \\
 &\approx&
 R\partial_R\left( {H^2\over R^2} R\partial_R\ln{\Sigma\over H}\right)\label{eq:eps2}
\ee
where the final expression is to leading order in $H^2/R^2$, valid when $d\ln\Sigma/d\ln R$ is of order unity.

\subsection{Perturbation Equations}
\label{app:derivations-perturbations}
Linearizing Equations~\eqref{eq:Fluid_momm_full} and~\eqref{eq:Fluid_cont_full} yields 
\begin{align}
\label{eq:3d_dudt}
    \partial_t v_R^{\prime} = & -\Omega \partial_\phi v_R^{\prime} + 2\Omega v_\phi^{\prime} - c_s^2 \partial_R \lambda^{\prime}, \\ 
\label{eq:3d_dvdt}
    \partial_t v_\phi^{\prime} = &
    - \Omega\partial_\phi  v_\phi^{\prime}
    -\left(2+R\partial_R\ln\Omega  \right) \Omega v_R^{\prime}  - \frac{c_s^2}{R}\partial_\phi \lambda^{\prime},\\
\label{eq:3d_dwdt}
    \partial_t v_z^{\prime} = & -\Omega \partial_\phi  v_z^{\prime} -c_s^2\partial_z{\lambda^{\prime}},\\
\label{eq:3d_dlambdadt}
    \partial_t \lambda^{\prime} = &
    -\Omega \partial_\phi \lambda^{\prime}
    -\frac{1}{R}\partial_R\left(R v_R^{\prime}\right) - \left(\partial_R\lambda\right)v_R^{\prime} - \frac{1}{R}\partial_\phi v_\phi^{\prime}  - \left(\partial_z \lambda\right)v_z^{\prime} - \partial_z v_z^{\prime}.
\end{align}
Following~\citet{2002ApJ...565.1257T} and~\citet{Ogilvie.2008.MNRAS}, we take the azimuthal dependency of linearized variables to be $\propto e^{-i\phi}$, as is appropriate for a warp, and we decompose the vertical dependency in Hermite polynomials. 
We further simplify by restricting the Hermite expansion to the leading-order contributions, which results in setting
\begin{align}
\label{eq-app:def-UR}
    \frac{v_R'}{\Omega R} & = \tilde{U}_R\frac{z}{H} e^{-i\phi}, \\
\label{eq-app:def-Up}
    \frac{v_\phi'}{\Omega R} & = \tilde{U}_\phi\frac{z}{H} e^{-i\phi}, \\
\label{eq-app:def-Uz}
    \frac{v_z'}{\Omega R} & = \tilde{U}_z e^{-i\phi}, \\
\label{eq-app:def-Lambda}
    \lambda' & = \tilde{\Lambda}\frac{z}{H} e^{-i\phi},
\end{align}
where $\tilde{U}_R$, $\tilde{U}_\phi$, $\tilde{U}_z$, and $\tilde{\Lambda}$ are complex coefficients that depend on $R$ and $t$.
Plugging these into Equations~\eqref{eq:3d_dudt} to~\eqref{eq:3d_dlambdadt} gives the evolution equations
\begin{align}
\label{eq:dprim_dt_ur}
    \Omega^{-1}\partial_t \tilde{U}_R & =
    i\tilde{U}_R + 2\tilde{U}_\phi + h^2R(\partial_R\ln{H})\tilde{\Lambda}
    -h^2R\partial_R\tilde{\Lambda},\\
\label{eq:dprim_dt_up}
    \Omega^{-1}\partial_t \tilde{U}_\phi & =
    i \tilde{U}_\phi - \left(2+ R \partial_R\ln{\Omega}\right) \tilde{U}_R + ih^2\tilde{\Lambda},  \\
\label{eq:dprim_dt_uz}
    \Omega^{-1}\partial_t \tilde{U}_z &= 
     i\tilde{U}_z -h \tilde{\Lambda}, \\
\label{eq:dprim_dt_lambda}
    \Omega^{-1}\partial_t \tilde{\Lambda} & =
    i\tilde{\Lambda} -R\partial_R\ln\left(\Omega \Sigma H R^2\right) \tilde{U}_R - R\partial_R \tilde{U}_R +i \tilde{U}_\phi + \frac{1}{h} \tilde{U}_z - hR\partial_R\ln{\left(\Sigma H^2\right)}\tilde{U}_z,
\end{align}
where 
\be
h=H/R
\ee
is the aspect ratio.
To derive Equation~\eqref{eq:dprim_dt_lambda}, we use Equations~\eqref{eq:dlambdadz_bg} and~\eqref{eq:rho_bg} to calculate $\partial_z\lambda$ and $\partial_R\lambda$, respectively.
In addition, although the factors of $z$ cancel from the first three equations, some of the terms in the precursor to Equation~\eqref{eq:dprim_dt_lambda} have coefficient $z$, and others have coefficient $z^3$.  
Since we are really extracting the projection of this equation onto the first Hermite polynomial, we replace those coefficients by their projections, which amounts to replacing $z\rightarrow H$ and $z^3\rightarrow 3H^3$.

We now consider the steady state, setting $\partial_t=0$ in Equations~\eqref{eq:dprim_dt_ur}-\eqref{eq:dprim_dt_lambda}.
Equation~\eqref{eq:dprim_dt_uz} gives $\tilde{\Lambda}=i\tilde{U}_z/h$.
We substitute this relation into the remaining three equations and eliminate $\tilde{U}_\phi$ by taking the combinations $-i\,\eqref{eq:dprim_dt_ur}+2\,\eqref{eq:dprim_dt_up}$ and $-i\,\eqref{eq:dprim_dt_ur}+\eqref{eq:dprim_dt_up} +\eqref{eq:dprim_dt_lambda}$.
The result is
\begin{align}
\label{eq:inv-primitive-2}
  \epsilon(\tilde U_R+h\tilde U_z)
    &=-hR\partial_R{\tilde U_z},
    \\
\label{eq:inv-primitive-1}
  \partial_R\left[
      \frac{\sigma}{2h}
      (\tilde U_R+h\tilde U_z)\right]&=0 ,
\end{align}
where $\sigma$ and $\epsilon$ are as defined in Equations~\eqref{eq:sigma} and~\eqref{eq:epsilon-2}.
These two equations may be solved for the two unknowns, $\tilde{U}_R$ and $\tilde{U}_z$.

\section{From Velocities to Warp and Torque}
\label{app:vectors}

We derive here the linear warp equations in the form that they appear in the main text (Equations~\eqref{eq:eom1}--\eqref{eq:eom2}), starting from Equations~\eqref{eq:inv-primitive-2}--\eqref{eq:inv-primitive-1}.
The two sets of equations are nearly identical, aside from being expressed in different variables. 
(We continue to ignore viscosity, but return to it in Section~\ref{app:derivations-viscosity}.)
A related goal here is to translate from the linear velocity amplitudes $\tilde{U}_R$ and $\tilde{U}_z$ to the important variables used in the body of the paper: spherically-radial velocity, inclination, warp, and torque. 
Throughout this Appendix, we work to linear order in inclination. 

\begin{itemize}
 \item Spherically-radial velocity amplitude ($\tilde{U}$): The combination $\tilde U_R+h\tilde U_z$ that appears in both Equations~\eqref{eq:inv-primitive-2} and \eqref{eq:inv-primitive-1} is the amplitude of the spherically-radial velocity, in contrast to $\tilde{U}_R$, which is for the cylindrically-radial component.  
 To see that, use $\vec{\hat r}=(R/r)\vec{\hat R}+(z/r)\vec{\hat z}$, to give
\begin{align}
\label{eq:vr-from-vR-vz}
  v_r'=\frac{R}{r}v_R'+\frac{z}{r}v_z'.
\end{align}
Substituting Equations~\eqref{eq-app:def-UR} and~\eqref{eq-app:def-Uz} then gives
\begin{align}
\label{eq:vr-from-primitive}
  \frac{v_r'}{\Omega R}
    &=\frac{z}{H}e^{-i\phi}
      \left[\frac{R}{r}\tilde U_R
       +\frac{H}{r}\tilde U_z\right]\\
    &\simeq \frac{z}{H}e^{-i\phi}
      (\tilde U_R+h\tilde U_z),
\end{align}
where we used $R/r=1+O(h^2)$ for material within a scale height 
($|z|\lesssim H$).  
We thus see that the spherically-radial amplitude is $\tilde{U}_R+h\tilde{U}_z$.
Physically, $v_r'$ is more relevant for the warp equations than $v_R'$ because $v_R'$ is artificially changed by a global tilt, even though a global tilt cannot affect the dynamics. 
For the purposes of the body of the paper, we define the rescaled amplitude of $v_r'$,
\begin{align}
\label{Upsi}
  \tilde U
      \equiv\frac{\tilde U_R+h\tilde U_z}{2h} \ , 
\end{align}
in terms of which
\begin{align}
\label{eq:vrU}
  v_r'\simeq 2\Omega z\,\tilde U e^{-i\phi}.
\end{align}
We rescale with  $2h$ in Equation~\eqref{Upsi} because it results in a particularly simple relation between torque and $\tilde{U}$ (see Equation~\eqref{eq:gder} below), and gives the relation $\tilde{U}=Q_4\tilde{\psi}$ without any prefactors, where $Q_4$ is the oft-used coefficient introduced in~\citet{Ogilvie.2013.MNRAS}.

\item Inclination ($\tilde{\hat{l}}$)  and warp ($\tilde{\psi}$): 
The complexified angular momentum per unit radius is
\begin{align}
\label{eq:Lcomplex-linear}
  (\vec{\hat x}+i\vec{\hat y})\cdot\vec L
  &\simeq \Omega R^3\!\int_0^{2\pi}\!\!d\phi
   \int_{-\infty}^{\infty}\!\!dz\,\rho e^{i\phi}
   \left[-i\frac{v_z'}{\Omega R}
      +i\frac{z}{R}\frac{v_R'}{\Omega R}
      -\frac{z}{R}\frac{v_\phi'}{\Omega R}
      -\frac{z}{R}\lambda'\right]\\
  &=\pi\Sigma\Omega R^3\left[
       -i\tilde U_z
       +h(i\tilde U_R-\tilde U_\phi-\tilde\Lambda)
     \right] \ ,
\end{align}
where in the first line we substituted the perturbed density $\rho_{\rm tot}\simeq\rho(1+\lambda')$ and velocity $\vec v_{\rm tot}=\Omega R\vec{\hat\phi}+\vec v'$ into the integral definition of $\vec{L}$ given by Equation~\eqref{eq-app:L-def0}, kept linearized terms, and converted the spherical-shell integral to a cylindrical integral (i.e.,  $\int r d\Omega \simeq \int d\phi dz$ in the small-$\beta$ limit).
The complexified inclination is therefore
\begin{align}
\label{eq:l-uz-relation} \tilde{\hat{l}} &\equiv  (\vhat{x}+i\vhat{y})\cdot\vec{L}/|\vec{L}| 
 \\
 &\simeq-i\tilde U_z +\frac{h}{2}\left(i\tilde U_R-\tilde U_\phi\right) \\
& \simeq-i\tilde U_z
\end{align}
after using $|\vec{L}|=2\pi\Sigma\Omega R^3$ and $h\tilde\Lambda=i\tilde U_z$ in the second line, and dropping the subdominant term in the third, which is smaller than $\tilde U_z$ by order $h^2/|2\alpha+i\epsilon|$.
The complexified warp is $\tilde{\psi}= r\,\partial_r\tilde{\hat l}$ (from Equation~\eqref{eq:psidef}), and thus
\begin{align}
    \tilde{\psi}&
    \simeq -ir\partial_r \tilde{U}_z . \label{eq:psiU}
\end{align}
Inserting Equations~\eqref{Upsi} and \eqref{eq:psiU} into Equations~\eqref{eq:inv-primitive-2} and \eqref{eq:inv-primitive-1} yields the linearized equations of motion in the form that they appear in the main text (aside from the viscous contribution),
\begin{align}
  2i\epsilon \tilde{U}
    &=\tilde{\psi},
    \label{eq:eom1a}
    \\
  \partial_r(
      {\sigma}
      \tilde{U})&=0 ,
      \label{eq:eom2a}
\end{align}
after replacing $R\partial_R\rightarrow r\partial_r$. 

\item Torque ($\tilde{G}_\perp$):
The perpendicular torque  $\vec{G}_\perp$ is defined in Equation~\eqref{eq:G_perp}. 
We shall neglect here its viscous contribution, and therefore consider Equation~\eqref{eq:G_perp_novis} to be its practical definition.
Its complexified form is
\begin{align}
\tilde{G}_\perp&\equiv 
   (\vhat{x}+i\vhat{y})\cdot \left[\int \rho v_r \left(\vec{r}\times\vec{v}\right) r^2d\Omega 
    \right]_{\perp}
   \\
   & \simeq -\Omega R^3 \int_0^{2\pi}\int_{-\infty}^{+\infty} \frac{z}{R} v_r' e^{i\phi} \rho dz d\phi \\
   & \simeq -2 \pi \Omega^2 H^2 R^2 \Sigma \tilde{U}
   \\
&= -\sigma \tilde{U} \label{eq:gder}
\end{align}
where in the second line we took the $\perp$ direction to be the unperturbed ($x$-$y$) plane, because the explicit $v_r$ is already linear order, and that also justifies switching from spherical to cylindrical coordinates;
in the third line we substituted the background $\rho$ (Equation~\eqref{eq:rho_bg}), and used Equation~\eqref{eq:vrU} to replace $v_r'$ .

\end{itemize}

\subsection{Derivation of Viscous Term}
\label{app:derivations-viscosity}

We take the viscous force per unit mass to be
\begin{align}
    \vec{f}_{\rm tot} = \frac{1}{\rho_{\rm tot}} \grad \cdot (\nu \rho_{\rm tot} \vec{\tau}_{\rm tot}),
\end{align}
where $\vec{\tau}$ is the stress tensor and $\nu$ is the kinematic viscosity,
\begin{align}
    \nu = \alpha c_s H,
\end{align}
with $\alpha$ being the viscosity parameter as in the~\citet{Shakura.1973.A&A} model.
This $\vec{f}_{\rm tot}$ is to be added to the right-hand side of Equation~\eqref{eq:Fluid_momm_full}.

We derive the perturbed $\vec{f}'$, which is to be inserted on the right-hand-side of the steady-state versions of Equations~\eqref{eq:3d_dudt}--\eqref{eq:3d_dwdt} by first working in the zero-inclination frame, where $v_z'=0$. 
We shall then rotate to obtain the general form. 
Anticipating that the vertical viscous force is small, Equation~\eqref{eq:3d_dwdt} implies $\lambda'=0$ when $v_z'=0$. 
Then,
\begin{align}
\label{eq:f_vis_0a}
    \vec{f}' = \frac{1}{\rho} \grad \cdot (\nu \rho \vec{\tau}').
\end{align}
The most important terms in $\vec{\tau}'$, to leading order in $h$, are
\begin{align}
\label{eq:tau_Rz}
    \tau'_{Rz} = \tau'_{zR} & = \partial_{z} v_{R}', \\
\label{eq:tau_pz}
    \tau'_{\phi z} = \tau'_{z \phi} & = \partial_{z} v_{\phi}' ,
\end{align}
as the main effect of  viscosity is to act on the sloshing-induced vertical shear in the horizontal velocity components \citep[see also][]{Papaloizou.1995.ApJ}.
Hence,
\begin{align}
\label{eq:f_vis_0}
    \vec{f}' &\simeq \frac{1}{\rho} \frac{\partial}{\partial z} \left[\nu \rho \left(\vhat{R} {\partial_z}v_R'  + \vhat{\phi}
    \partial_z
    v_{\phi}'\right)\right] \\
    &\simeq -\alpha z\Omega \left[\left(\partial_{z} v_{R}'\right)\vhat{R} + \left(\partial_{z} v_{\phi}'\right)\vhat{\phi}\right] 
    \\
    &\simeq -\alpha v_{R}' \Omega \left[\vhat{R} - \left(\frac{i}{2}\right)\vhat{\phi}\right], \label{eq:fpr}
\end{align}
where we keep leading order terms by assuming $\partial_R,\partial_{\phi}\to\mathcal{O}(1)$ and $\partial_{z}\to\mathcal{O}(1/h)$ \citep[see also][]{Papaloizou.1995.ApJ}, and in the third equality we eliminate $v_{\phi}'$ by using the dominant contribution from Equation~\eqref{eq:3d_dudt}.

In order to rotate $\vec{f}'$, we must substitute $v_R'\rightarrow v_r'$ in Equation~\eqref{eq:fpr}; other contributions from the rotation are higher order.
The result is that Equations~\eqref{eq:dprim_dt_ur}--\eqref{eq:dprim_dt_up} are to be modified by adding to their respective right-hand sides $-2\alpha h \tilde{U}$ and $i\alpha h \tilde{U}$.
Finally, when we carry through the manipulation described above Equation~\eqref{eq:inv-primitive-2}, the viscous force adds $4i\alpha h \tilde{U}$ to the right-hand side of that equation, which thereby converts Equations~\eqref{eq:eom1a}--\eqref{eq:eom2a} to
\begin{align}
  (4\alpha+2i\epsilon) \tilde{U}
    &=\tilde{\psi},
    \label{eq:eom1b}
    \\
  \partial_r(
      {\sigma}
      \tilde{U})&=0 .
      \label{eq:eom2b}
\end{align}
Note that we drop a viscous contribution to Equation~\eqref{eq:eom2b}, because it is smaller than the existing term  by $\mathcal{O}(\alpha)$. 
Our viscous term is the same as in Equation~(A54) of~\citet{Lubow.2000.ApJ}.

\section{Angular Momentum Conservation}
\label{app:nonlinear}

We derive the exact nonlinear equation for the angular momentum in a
warped disk, and show that the two projections of that equation quantify how $\vec{G}_\perp$ drives accretion, and  how $\vec{G}_\perp$ varies with radius. 
Our derivation is closely related to the global warped-disk equations of~\citet{Ogilvie.2013.MNRAS}, but is formulated in terms of the quantities measured in our simulations.
The equations of mass and angular momentum conservation are
\begin{align}
\label{eq:app-mass-cons}
    \partial_t\mathcal M+\partial_r\dot M=0,\\
\label{eq:app-L-cons}
    \partial_t(\vec{h}{\cal M}) +
    \partial_r\vec{G}
    = 0,
\end{align}
where 
\begin{align}
\label{eq:app-M-def}
    \mathcal M
    &\equiv
    \int \rho r^2 d\Omega 
\\
\label{eq:app-Mdot-def}
    \dot M
    &\equiv
    \int \rho v_r r^2d\Omega  \\
    \vec{h}&\equiv \vec{L}/{\cal M}  
    \\
\vec{G}&\equiv \int \rho v_r (\vec{r\times v})r^2d\Omega + \vec{F}_{\rm visc} \ ,
\label{eq:app-Gtot} 
\end{align}
which represent, in turn, the mass per unit radius, mass flux, specific angular momentum, and torque.  
Subtracting $\vec{h}$ times Equation~\eqref{eq:app-mass-cons} from Equation~\eqref{eq:app-L-cons} gives
\begin{align}
{\cal M}\partial_t\vec{h}+\partial_r\vec{G}-\vec{h}\partial_r\dot{M}&=0 \ .
\label{eq:hdot}
\end{align}
We decompose Equation~\eqref{eq:hdot} into its components parallel and perpendicular to $\vhat{l}\equiv \vec{h}/h$, which yields respectively,
\begin{align}
    {\cal M}\partial_t h + \partial_r G_\parallel -{1\over r} \vec{\psi}\cdot\vec{G}_\perp - h\partial_r\dot{M} &= 0 \label{eq:hpar} \\
    {\cal M}h\partial_t\vhat{l}+{1\over r}G_\parallel \vec{\psi}+\partial_r\vec{G}_\perp + {1\over r}\vhat{l}\vec{\psi}\cdot \vec{G}_\perp &= 0 
    \label{eq:hperp}
\end{align}
after using the definition of $\vec{\psi}$ (Equation~\eqref{eq:psidef}) and decomposing $\vec{G}$ into its parallel and perpendicular components
\begin{align}
    \vec{G}&= G_\parallel\vhat{l} + \vec{G}_\perp,
\end{align}
Equations~\eqref{eq:hpar}--\eqref{eq:hperp} are exact.
They provide the starting point for the approximations used in the main text.
In the remainder of this Appendix, we simplify these equations under the assumptions appropriate to the disks considered in this paper.

The parallel equation (Equation~\eqref{eq:hpar}) provides the mass accretion rate $(\dot{M})$. 
Defining the parallel internal torque $G_\parallel^{\rm in}$ by removing the accretional contribution,
\begin{align}
\label{eq:gpar}
    G_\parallel^{\rm in} &\equiv G_\parallel-\dot{M}h \ ,
\end{align}
implies
\begin{align}
    \dot{M}&= {1\over r\partial_r h}\left[\vec{\psi}\cdot\vec{G}_\perp - r\partial_r G_\parallel^{\rm in}  \right] \ .
\label{eq:mdotapp}
\end{align}
We have set $\partial_t h=0$, which is virtually always the case, as $h\simeq r^2\Omega$ is approximately Keplerian. 
Equation~\eqref{eq:mdotapp} quantifies how accretion is driven by both a warp and viscosity, as discussed further in Section~\ref{sec:accretion}, and also verified with simulations in Figure~\ref{fig:simulation-mid-Mdot}.

We turn next to the perpendicular equation (Equation~\eqref{eq:hperp}).
We assume throughout the paper that the disk is in warp steady
state (with one exception, to be specified below). We may thus set
$\partial_t \vhat{l}=0$, which gives
\begin{align}
   r \partial_r\vec{G}_\perp &=  - 
   \vhat{l}\vec{\psi}\cdot \vec{G}_\perp - G_\parallel \vec{\psi} \ .
   \label{eq:gpf}
\end{align}
This is almost the same as the parallel transport equation used
in the nonlinear theory (Equation~\eqref{eq:dGdr-vec}),
which drops the $G_\parallel \vec{\psi}$ term. 
To show that term is indeed small, 
we first project Equation~\eqref{eq:gpf} perpendicular to
$\vhat{l}$,
\begin{align}
P_\perp (r\partial_r\vec{G}_\perp) = -G_\parallel \vec{\psi}
\end{align}
where $P_\perp\equiv 1-\vhat{l}\vhat{l}\cdot$. 
Therefore
\begin{align}
{|P_\perp (r\partial_r\vec{G}_\perp)|
\over
|\vec{G}_{\perp}|
}
&\sim {G_\parallel \psi\over |\vec{G}_{\perp}|} 
\sim \textrm{max}\left\{\alpha^2,\psi^2  \right\}  \ ,
\end{align}
after using the estimates in Section~\ref{sec:accretion} which give $G_\parallel =\dot{M}h+G_\parallel^{\rm in} \sim \sigma\alpha$max($\left\{1,{\psi^2\over\alpha^2}\right\}$) and $|\vec{G}_{\perp}|\sim \sigma\psi/\alpha$.
We conclude that the parallel transport equation holds, i.e., $P_\perp (r\partial_r\vec{G}_\perp)\approx 0$, with fractional corrections of order $\max\left\{\alpha^2,\psi^2  \right\}\ll 1$. 

To conclude this Appendix, we note that the $\partial_t \vhat{l}$ term that we previously dropped from Equation~\eqref{eq:hperp} does contribute to simulation C30, as discussed in  Section~\ref{sec:nonlinear-torque}.
In order to quantify that, we take the dot product of Equation~\eqref{eq:hperp} with $\vhat{\psi}$, getting
\begin{align}
    \mathcal{M}h\left(\partial_t\vhat{l}\cdot\vhat{\psi} \right) + \frac{|\vec{\psi}|}{r}\dot{M} h
    - \partial_r|\vec{G}_\perp| \simeq  0,
\label{eq:app-h-evolve}
\end{align}
where the $\dot{M}$ term is the dominant component of $G_{\parallel}$ and the $\partial_r |\vec{G}_{\perp}|$ term comes from using the approximation $ -\vhat{\psi} \simeq \vec{G}_{\perp}/|\vec{G}_{\perp}|$ (valid for $|\epsilon|\ll \alpha$). 
Rearranging the terms gives Equation~\eqref{eq:dGWdr-exact2}.

\section{Details of Simulation}
\label{app:simulation}

\subsection{Grid and Boundary Conditions}
\label{app:simulation-boundary}

Our simulations are performed with Athena++
\citep{Stone.2020.ApJS}.
We adopt spherical polar coordinates and uniformly spaced grid cells  in $\{r,\theta,\phi\}$, with the azimuthal angle $\phi$ ranging from $0$ to $2\pi$ and the radial $r$ and polar $\theta$ coverages shown in Table~\ref{tab:sims2}. 
The $\phi$ boundary is periodic.  Two layers of ghost cells are attached to each $r$ and $\theta$ boundary to implement boundary conditions.

The $\theta$ cutoffs are placed sufficiently far from the disk midplane ($\geq10H$ away at $r=R_0$, $\geq5.5H$ at $r=1.5R_0$, and $\geq2.5H$ at $r=3.5R_0$) to ensure they do not influence the disk evolution.
We impose reflective boundary conditions in $\theta$, which are found to be the best for maintaining the vertical hydrostatic equilibrium of the disk and minimizing spurious inflows or outflows.
Specifically, we copy the values of density $\rho$, radial velocity $v_r$, and azimuthal velocity $v_{\phi}$ from the last active cells into the ghosts, while the polar velocity $v_{\theta}$ is copied with its sign reversed. 
Similar boundary conditions have been used in a number of previous studies \citep[e.g.,][]{Zhu.2019.MNRAS,Kimmig.2024.A&A}.

The radial boundary condition needs to achieve two goals: (i) keeping the disk at fixed tilts, and (ii) allowing the gas to flow freely.
We denote quantities in the first/last active cells with $'$ and those in the ghost cells with $''$.
For goal (i), we hold the density in the ghost cells at their initial values, i.e.,
\begin{align}
    \rho'' = \rho'' (t=0).
\end{align}
For (ii), we set the velocity in ghost cells in three steps:
(1)
convert the spherical velocities in the first/last
active cell, $(v_R',v_{\phi}',v_{z}')$, to  cylindrical
ones, $(v_R',v_{\phi}',v_{z}')$, with $\vhat{z}$ pointing at the direction of the disk plane;
(2) calculate the cylindrical components for the ghost cells as
\begin{align}
\label{eq:v_R-ghost}
    v_{R}'' & = v_{R}' \left(\frac{R''}{R'}\right)^{-1/2}, \\
\label{eq:v_phi-ghost}
    v_{\phi}'' & = v_{\phi}' \left(\frac{R''}{R'}\right)^{-1/2}, \\
\label{eq:v_z-ghost}
    v_{z}'' & = 0;
\end{align}
then (3) convert them to the spherical-polar components $(v_r'',v_\theta'',v_\phi'')$ and assign these values to the ghost cells.

\subsection{Initial Condition and Tilting}
\label{app:simulation-initial}

The initial disk is set in two steps: first set up a disk in its flat background state, and then form a warped structure by tilting the disk differentially.
We use an initial background surface density profile
\begin{align}
\label{eq-app:linear-theory-background-Sigma}
    \Sigma(r) = \Sigma_0 r^{-3/2} \frac{1}{f_{\rm gap}(r)},
\end{align}
where 
\begin{align}
\label{eq:linear-theory-background-f}
    f_{\rm gap}(r) = 1 + \frac{K-1}{2} \left[\tanh{\left(\frac{r-R_a}{\Delta_a}\right)} - \tanh{\left(\frac{r-R_b}{\Delta_b}\right)}\right]
\end{align}
controls the shape of the gap.
The parameters $R_a$ and $R_b$ are the locations of the inner and outer gap edges, $\Delta_a$ and $\Delta_b$ are the steepness of the edges, and the constant $K$ determines the depth of the gap. 
We use parameter values $(R_a,\ R_b,\ \Delta_a,\  \Delta_b,\ K) = (1,\  2,\ 0.1,\ 0.2,\ 19)$ in all simulations.
The background volume density $\rho$ and $\Omega$ are set as in Appendix~\ref{app:derivations-background}, and the vertical velocity $v_z$ is set to zero.
The initial radial $v_r$ is set to zero in C03 and the three unbreaking simulations, and to the linear theory prediction in C10 to C40.

To apply a radially varying tilting profile
\begin{align}
    \vhat{l} = \left[\sin{\beta}\cos{\gamma}, \sin{\beta}\sin{\gamma},\cos{\beta}\right],
\end{align}
we rotate the fluid field at each $\vec{r}_{\rm pre}$ to the new coordinate $\vec{r}_{\rm post}=(r,\theta',\phi')$, defined as 
\begin{align}
    \vec{r}_{\rm post} = \tens{R}_z(\gamma)\tens{R}_y(\beta) \vec{r}_{\rm pre},
\end{align}
where $\tens{R}_z(\gamma)$ and $\tens{R}_y(\beta)$ are the standard 3D rotational matrices around the $\vhat{z}$ and $\vhat{y}$ axes, respectively; 
the subscripts represent pre- and post-rotation.
When we calculate $\vec{r}_{\rm post}$, we convert $\vec{r}_{\rm pre}$ into Cartesian coordinates so that $\tens{R}_z(\gamma)$ and $\tens{R}_y(\beta)$ can be applied;
the resulting $\vec{r}_{\rm post}$ is also in Cartesian coordinates, based on which we get spherical-polar coordinates $(r,\theta',\phi')$.
As we rotate a fluid element from $\vec{r}_{\rm pre}$ to $\vec{r}_{\rm post}$, we change its velocity vector to
\begin{align}
    \vec{v}_{\rm post} = \tens{R}_z(\gamma)\tens{R}_y(\beta) \vec{v}_{\rm pre}
\end{align}
and preserve its density $\rho$.

When we analyze a simulation, we reverse this tilting procedure using the real-time measurement of $\beta$ and $\gamma$.
This allows us to map from the code coordinates $\vec{r}_{\rm sim}$ to the disk-plane coordinates $\vec{r}_{\rm pre}$ via
\begin{align}
    \vec{r}_{\rm pre} = \tens{R}_y(-\beta)\tens{R}_z(-\gamma) \vec{r}_{\rm post}.
\end{align}
The disk-plane snapshots in Figures~\ref{fig:simulation-linear-primitive-field} and~\ref{fig:simulation-mid-bouncing} are obtained in this way.

\subsection{Viscosity}
The public version of Athena++ applies constant kinematic viscosity $\nu$ by default.
We implement the $\alpha$ viscosity prescription by manually enrolling a spatially varying $\nu$ in the problem /generator.\footnote{
\parbox[t]{0.45\textwidth}{\raggedright
See details on Athena++'s discussion forum: \url{https://github.com/PrincetonUniversity/athena/discussions/411}.}}

\subsection{Integration Scheme}

Local-Lax-Friedrichs method (LLF) is adopted to solve the hydrodynamic equations in our simulations, where the spatial reconstruction of the primitive fluid quantities is done using the piecewise linear method (PLM).
We perform time integrations using the second-order accurate Runge-Kutta/Heun's method (RK2).
All of the numerical methods here are implemented in the public version of Athena++.\footnote{
\parbox[t]{0.45\textwidth}{\raggedright
We thank Alexander Dittmann for his suggestions on the integration scheme, which improved numerical stability.}}

At runtime, the simulation domains are typically divided into $4\times8\times13$ meshblocks in $r$, $\theta$ and $\phi$ directions, processed in parallel on 416 cores using MPI.
Each simulation typically takes 24 hours of walltime to integrate for a time of 150, as measured in code units.

\bibliography{draft_ref}{}
\bibliographystyle{aasjournalv7}

\end{document}

%% file: __new_commands__.tex
\renewcommand{\vec}[1]{\boldsymbol{#1}}
\newcommand{\vhat}[1]{\vec{\hat{{#1}}}}
\newcommand{\tens}[1]{{\bf #1}}
\newcommand{\grad}[1]{\vec{\nabla} #1}

